\documentclass[sn-mathphys-num,pdflatex]{sn-jnl}
\usepackage{amsmath,amssymb}
\let\orcidlogo\relax
\usepackage{orcidlink}
\numberwithin{equation}{section}
\newtheorem{theorem}{Theorem}[section]
\newtheorem{corollary}[theorem]{Corollary}
\newtheorem{lemma}[theorem]{Lemma}
\newtheorem{proposition}[theorem]{Proposition}
\theoremstyle{definition}
\newtheorem{definition}[theorem]{Definition}
\newtheorem{example}[theorem]{Example}

\begin{document}

\title{Measures of Noncommutativity and the Bell--CHSH Inequality in Jordan Algebras}
\author*{\fnm{Yuichiro} \sur{Kitajima}\,\orcidlink{0000-0001-8804-4814}}\email{kitajima.yuichirou@nihon-u.ac.jp}
\affil*{\orgdiv{College of Industrial Technology}, \orgname{Nihon University}, \orgaddress{\street{2-11-1 Shin-ei}, \city{Narashino}, \state{Chiba} \postcode{275-8576}, \country{Japan}}}

\abstract{
We define a positive algebraic measure of noncommutativity on arbitrary unital JB algebras as the negative of the commutator-square polynomial formulated in Jordan's 1933 paper. We then investigate its quantitative relation to violations of the Bell--CHSH inequality in JBW algebras. We regard mutually operator-commuting subalgebras of a single algebra as subsystems, formulating correlations between observables without tensor products. For locally operator-commuting quadruples of contractions, we derive correlation bounds in terms of local noncommutativity measures. For a fixed locally operator-commuting quadruple of symmetries, let $\beta$ be the supremum of the normalized Bell--CHSH correlation over normal states. We obtain $\beta^2=1+\frac{1}{4}\|C_a\circ C_b\|^{1/2}$, where $C_a$ and $C_b$ are the local noncommutativity measures. Under the Schlieder property, this simplifies to $\beta^2=1+\frac{1}{4}\sqrt{\|C_a\|\,\|C_b\|}$. 
}


\maketitle

\section{Introduction}\label{introduction-section}

This paper evaluates the Bell--CHSH correlation of locally operator-commuting subsystems of a Jordan algebra in terms of Jordan's measure of noncommutativity. In the standard complex Hilbert space formulation of quantum mechanics, physical observables are represented as self-adjoint operators. However, for two self-adjoint operators $a$ and $b$, their ordinary associative product $ab$ is not self-adjoint unless $a$ and $b$ commute. Hence $ab$ does not directly represent a measurable physical quantity. Jordan~\cite[\S1, p.~285]{jordan1933multiplikation} took addition and powers of a single observable as operations with direct physical meaning. The powers describe functions of the outcomes of that observable. Addition is characterized through expectation values. Von Neumann~\cite[\S IV.1, pp.~164--165, conditions E and B$'$]{von1932mathematische} stipulated that arbitrary quantities have a sum that does not depend on the expectation functional, and that the expectation of this sum equals the sum of the individual expectations. In condition B$'$, he stated the corresponding linearity for real linear combinations. For quantities that are not jointly measurable, the expectation identity characterizes the sum implicitly. It does not supply a procedure for measuring the sum by combining the individual measurement procedures. On this basis, Jordan emphasized that the associative product of noncommuting observables lacks direct physical meaning (our translation):\footnote{Original German text~\cite[p.~285]{jordan1933multiplikation}: ``Dagegen ist die \emph{Multiplikation} $AB=E$ zweier \emph{nichtvertauschbarer} (nicht zugleich me\ss barer) Gr\"o\ss en keiner unmittelbaren physikalischen Deutung f\"ahig; sondern nur der Ausdruck $F=AB+BA$ ist anschaulich deutbar, n\"amlich durch $F=(A+B)^2-A^2-B^2$, wo auf der rechten Seite nur anschaulich deutbare Operationen (Addition, Quadrieren) vorkommen.''}
\begin{quote}
By contrast, the \emph{multiplication} $AB=E$ of two \emph{noncommuting} (not simultaneously measurable) quantities admits no direct physical interpretation; only the expression $F=AB+BA$ is intuitively interpretable, namely through $F=(A+B)^2-A^2-B^2$, where only intuitively interpretable operations (addition, squaring) appear on the right-hand side~\cite[p.~285]{jordan1933multiplikation}.
\end{quote}
Calling the symmetrized operation $\frac{1}{2}(ab+ba)$ \emph{quasi-multiplication} (\emph{Quasimultiplikation}), Jordan concluded that the measurement statistics of a quantum system require nothing beyond it (our translation):\footnote{Original German text~\cite[p.~286]{jordan1933multiplikation}: ``Nach dem soeben Festgestellten h\"angt die gesamte Statistik der Messungen, die an einem quantenmechanischen System ausgef\"uhrt werden k\"onnen, nur von den Quasimultiplikationsbeziehungen, nicht von den vollst\"andigen Multiplikationsbeziehungen zwischen den me\ss baren Gr\"o\ss en dieses Systems ab.''}
\begin{quote}
According to what has just been established, the entire statistics of the measurements that can be performed on a quantum-mechanical system depends only on the quasi-multiplication relations, not on the complete multiplication relations between the measurable quantities of this system~\cite[p.~286]{jordan1933multiplikation}.
\end{quote}

The product constructed from these operations that remains closed within the space of observables is the symmetric product
\[
a\circ b := \frac{1}{2}(ab+ba) = \frac{1}{2}\{(a+b)^2 - a^2 - b^2\}.
\]
Abstracting this product by imposing bilinearity, commutativity, and the Jordan identity yields a Jordan algebra. Equipping it with a compatible complete norm gives a JB algebra~\cite[\S2, pp.~13--14]{alfsen1978gelfand}. The state space of a JB algebra is geometrically characterized in~\cite{alfsen1978state}. Further assuming the existence of a Banach predual gives a JBW algebra~\cite{shultz1979normed,hancheolsen1984jordan}. A central motivation for Jordan algebras is to formulate quantum theory purely through physically interpretable relations among observables. This approach avoids operations such as the associative product, which have no direct operational correlate. Our main results and correlation bounds are formulated purely in terms of Jordan operations. As an auxiliary device, our proofs use associative products only inside enveloping $C^*$-algebras of two-generated JC subalgebras (Section~\ref{noncommutativity-measures-section}) and inside the enveloping von Neumann algebra of the JW summand (Sections~\ref{CHSH-square-section} and~\ref{main-theorem-section}).

Noncommutativity is ordinarily described by the associative commutator $[a,b]=ab-ba$. Because $[a,b]$ is not self-adjoint in general, it does not directly represent an observable. By contrast, Jordan~\cite[p.~286]{jordan1933multiplikation} expressed the commutator square using quasi-multiplication. He described it as a measure of the accuracy attainable in simultaneous measurements (our translation):\footnote{Original German text~\cite[p.~286]{jordan1933multiplikation}: ``Anschauliche Bedeutung besitzt z.~B. das \emph{Quadrat} $(AB-BA)^2$ der selber nicht anschaulich deutbaren Gr\"o\ss e $AB-BA$. (Dieses Quadrat gibt ein Ma\ss\ f\"ur die bei Messung von $A$ und $B$ \emph{zugleich} bestenfalls erreichbare Genauigkeit). Tats\"achlich kann dieses Quadrat aber auch unter alleiniger Benutzung der Operation (1) definiert werden: \dots''}
\begin{quote}
For example, the \emph{square} $(AB-BA)^2$ of the quantity $AB-BA$, which is not itself intuitively interpretable, possesses an intuitive meaning. (This square provides a measure for the accuracy that can at best be attained when measuring $A$ and $B$ \emph{simultaneously}.) Indeed, this square can also be defined using operation (1) [$F = AB + BA$] alone:
\[
\begin{aligned}
(AB - BA)^2 &= (AB + BA)^2 + 2(A^2 B^2 + B^2 A^2) \\
&\quad - \{ A(AB^2 + B^2 A) + (AB^2 + B^2 A)A \} \\
&\quad - \{ B(BA^2 + A^2 B) + (BA^2 + A^2 B)B \}.
\end{aligned}
\]
\end{quote}
Taking the negative of Jordan's polynomial yields a positive intrinsic measure of noncommutativity $C(a,b)$ in any unital JB algebra (Section~\ref{noncommutativity-measures-section}, Definition~\ref{def:measure_C}). On projections, this measure agrees with the intrinsic incommensurability element of Hamhalter and Sobot\'{\i}kov\'a~\cite[Definition~2, pp.~343--344]{hamhalter2016bell} (Proposition~\ref{prop:measure_properties}).

Jordan originally interpreted this commutator square in terms of the accuracy attainable in simultaneous measurements of two observables. From a modern standpoint, however, a primary significance of Jordan's measure of noncommutativity lies in the quantitative evaluation of the Bell--CHSH inequality~\cite{bell1964einstein,clauser1969proposed}. In quantum mechanics, violation of the Bell--CHSH inequality requires local noncommutativity on both subsystems, and Jordan's algebraic measure $C(a,b)$ controls the upper bounds on Bell--CHSH correlations in Jordan algebras. Under local operator commutativity, it also determines the maximal correlation exactly for symmetries. For general contractions, we obtain an upper bound and a spectral criterion. 

The Bell--CHSH inequality is customarily formulated on the tensor product $\mathcal{H}_1\otimes\mathcal{H}_2$ of spatially separated composite systems, where the maximal quantum correlation is $2\sqrt{2}$~\cite{cirel1980quantum}. This paper does not address the general problem of constructing physical composite systems from two arbitrary Jordan algebras. Instead, we view mutually operator-commuting subalgebras of a single algebra as subsystems. Operationally, operator commutativity ensures that every pair of local binary measurements admits a joint probability distribution whose marginals are independent of the distant setting (Section~\ref{preliminary-section}), extending the commuting-subalgebra framework of algebraic quantum theory without invoking a tensor product. In the setting of $C^*$-algebras and von Neumann algebras, Summers and Werner~\cite{summers1987bell} developed this approach, formulating a general framework for Bell correlations and specializing it to local algebras in quantum field theory. Landau~\cite{landau1987violation} determined maximal violations in terms of commutator norms. Halvorson and Clifton~\cite[Proposition~1 and the text following it, p.~1713]{halvorson2000generic} proved norm density of Bell-correlated normal states for commuting pairs of von Neumann algebras of infinite type satisfying the Schlieder property. 

In Jordan algebras, Bohata and Hamhalter~\cite{bohata2010bell} studied the structure of maximal violators and showed that the spin factor $V_2$ is responsible for maximal correlations in a faithful state. Hamhalter and Sobot\'{\i}kov\'a~\cite[Theorem~1, p.~341]{hamhalter2016bell} proved that Bell-correlated states are norm dense across two mutually operator-commuting, S-independent, nonmodular JBW subalgebras (the Jordan-algebraic counterparts of infinite von Neumann algebras). They also introduced the incommensurability element that Section~\ref{noncommutativity-measures-section} generalizes. Hamhalter and Turilova~\cite{hamhalter2024violation} formulated Bell inequalities for JB$^*$ triples (a generalization of JB$^*$ algebras) and JB$^*$ algebras, where the basic bound does not require operator commutativity of the subsystems. These works give structural characterizations and density results. In contrast, the present paper derives an exact formula for the maximal correlation of a fixed quadruple in terms of a noncommutativity measure, and it treats the purely exceptional summand.

Using the negative of Jordan's commutator square $C(a,b)$, we evaluate Bell--CHSH correlations across arbitrary unital JBW algebras under local operator commutativity. The two main steps are an explicit positive decomposition of the unsharpness defect for fixed contractions and a rank argument showing why the purely exceptional summand cannot contribute to a violation under cross-party operator commutativity. For symmetries the defect vanishes, and the resulting exact norm formula expresses the maximal Bell--CHSH correlation directly in terms of the local noncommutativity measures $C_a$ and $C_b$, extending Landau's fixed-measurement result~\cite[eqs.~(1) and (3), Proposition~3, pp.~54--55]{landau1987violation} to the JBW setting. The CHSH square and defect are computed directly in a JB algebra. The relation between the cross term and the local noncommutativity measures uses associative calculations on the JW summand and the rank-$3$ constraint on the purely exceptional summand.

The remainder of the paper is organized as follows. Section~\ref{preliminary-section} summarizes the necessary background on JB and JBW algebras and local operator commutativity. Section~\ref{noncommutativity-measures-section} formulates the noncommutativity measure $C(a,b)$ and investigates its properties. Section~\ref{CHSH-square-section} derives the square identity and positive defect decomposition in a JB algebra. Section~\ref{exceptional-jordan-algebras-section} derives correlation bounds when one side is associative and proves that the Bell--CHSH inequality cannot be violated in the purely exceptional summand of a JBW algebra. Section~\ref{main-theorem-section} characterizes the upper bounds and exact suprema of Bell--CHSH correlations in terms of $C(a,b)$. Finally, Section~\ref{concluding-remarks-section} summarizes our findings.

\section{Mathematical Preliminaries}\label{preliminary-section}

\begin{definition}\label{def:jordan_jb_jbw}
\begin{itemize}
\item A \emph{real Jordan algebra} is a real vector space $A$ equipped with a bilinear product $\circ$ satisfying $a\circ b = b\circ a$ and $a^2\circ(a\circ b) = a\circ(a^2\circ b)$ for all $a,b\in A$. For example, if $\mathcal{H}$ is a complex Hilbert space, the real vector space $B(\mathcal{H})_{\mathrm{sa}}$ of all bounded self-adjoint linear operators on $\mathcal{H}$ equipped with the symmetric product $a\circ b = \frac{1}{2}(ab+ba)$ forms a real Jordan algebra.
\item A \emph{JB algebra} $J$ is a real Jordan algebra equipped with a complete norm satisfying $\|a\circ b\|\leq\|a\|\|b\|$, $\|a^2\|=\|a\|^2$, and $\|a^2\|\leq\|a^2+b^2\|$ for all $a,b\in J$ (\cite[\S2, pp.~13--14]{alfsen1978gelfand}; \cite[\S3.1.3--3.1.4]{hancheolsen1984jordan}). For instance, $B(\mathcal{H})_{\mathrm{sa}}$ (and more generally the self-adjoint part of any $C^*$-algebra) with the operator norm is a JB algebra. Throughout this paper, all JB algebras are assumed to be unital with $1\neq 0$ (so $J\neq\{0\}$), and for $\lambda\in\mathbb{R}$ we write $\lambda\cdot 1$ (or simply $\lambda$ in order inequalities such as $-1\leq a\leq 1$) for the scalar multiple of the unit $1$.
\item A \emph{JBW algebra} is a JB algebra that is the dual of a Banach space (\cite[Theorem~2.3]{shultz1979normed}; \cite[Theorem~4.4.16]{hancheolsen1984jordan}); its predual is unique and consists of all normal linear functionals. JBW algebras are the Jordan counterparts of von Neumann algebras; in particular, $B(\mathcal{H})_{\mathrm{sa}}$ and the self-adjoint part of any von Neumann algebra are JBW algebras.
\item A \emph{JC algebra} is a norm-closed Jordan subalgebra of $B(\mathcal{H})_{\mathrm{sa}}$ for some complex Hilbert space $\mathcal{H}$ (or a JB algebra isometrically isomorphic to one), and a \emph{JW algebra} is an ultraweakly (weak$^*$) closed Jordan subalgebra of $B(\mathcal{H})_{\mathrm{sa}}$ (or a JBW algebra Jordan isomorphic to one). A general JBW algebra need not be a JW algebra.
\end{itemize}
\end{definition}

Although the Jordan product $\circ$ is not associative in general, the Jordan identity $a^2\circ(a\circ b)=a\circ(a^2\circ b)$ ensures power-associativity~\cite[p.~31]{jordan1934algebraic}. Defining powers inductively by $a^1:=a$ and $a^n:=a\circ a^{n-1}$ yields $a^m\circ a^n=a^{m+n}$ for all positive integers $m,n$. Powers of a single observable, and hence functions of its measurement outcomes, are therefore unambiguously defined without an associative product.

\begin{definition}\label{def:special_exceptional}
A real Jordan algebra is called \emph{special} if it embeds as a Jordan subalgebra of an associative real algebra equipped with the symmetrized product $a\circ b=\frac{1}{2}(ab+ba)$. It is called \emph{exceptional} if no such embedding exists. A JB algebra (in particular, a JBW algebra) is called \emph{purely exceptional} if every Jordan homomorphism from it into a JC algebra is zero~\cite[\S2.5]{van2020commutativity}.
\end{definition}

\begin{definition}\label{def:positive_operator_commuting}
Let $J$ be a unital JB algebra and let $a,b\in J$.
\begin{itemize}
\item An element $c\in J$ is \emph{positive} (written $c\geq 0$) if it is a square in $J$; we write $a\leq b$ to mean $b-a\geq 0$.
\item For each $a\in J$, define the linear multiplication operator $T_a : J\to J$ and the \emph{quadratic operator} $U_a : J\to J$ (giving the quadratic representation $a\mapsto U_a$) by
\[
T_a x := a\circ x, \qquad U_a x := 2a\circ(a\circ x)-a^2\circ x \qquad (x\in J).
\]
We say that $a$ and $b$ \emph{operator commute} if $[T_a,T_b]=0$.
\end{itemize}
\end{definition}

In the Hilbert-space setting $J = B(\mathcal{H})_{\mathrm{sa}}$, positivity ($c \geq 0$) coincides with the usual positivity of bounded self-adjoint operators. The quadratic operator takes the form $U_a x = axa$ for all $a,x\in B(\mathcal{H})_{\mathrm{sa}}$. Moreover, $[T_a,T_b]x = \frac{1}{4}[[a,b],x]$, so two operators $a,b\in B(\mathcal{H})_{\mathrm{sa}}$ operator commute if and only if they commute in the usual associative sense, $ab=ba$ (Lemma~\ref{lem:jc_commutativity}).

\begin{definition}\label{def:contraction_symmetry}
Let $J$ be a unital JB algebra.
\begin{itemize}
\item An element $a\in J$ is called a \emph{contraction} if $\|a\|\leq 1$. In a unital JB algebra, $\|a\|\leq 1$ is equivalent to $-1\leq a\leq 1$, which implies $0\leq a^2\leq 1$~\cite[Proposition~3.3.10]{hancheolsen1984jordan}. For the associated binary effect $e=(1+a)/2$, the condition $-1\leq a\leq 1$ corresponds to $0\leq e\leq 1$.
\item An element $a\in J$ is called a \emph{symmetry} if $a^2=1$. Every symmetry is a contraction satisfying $\|a\|=1$ and $-1\leq a\leq 1$, and symmetries stand in one-to-one correspondence with projections $p\in J$ ($p^2=p$) via $a=2p-1$ and $p=(1+a)/2$. In $B(\mathcal{H})_{\mathrm{sa}}$, projections $p^2=p$ are orthogonal projections and symmetries $a^2=1$ are self-adjoint unitary operators (with spectrum in $\{-1,1\}$). Physically, symmetries correspond to sharp binary projective measurements.
\end{itemize}
\end{definition}

We collect below the standard results on JB and JBW algebras used throughout the paper.

\begin{theorem}\label{thm:associative_jb}
Every unital associative JB algebra is isometrically isomorphic to $\mathcal{C}(X,\mathbb{R})$ for some compact Hausdorff space $X$~\cite[Theorem~3.2.2]{hancheolsen1984jordan}. Continuous functional calculus and the spectral theorem hold for any single element $a$ in a unital JB algebra $J$~\cite[Theorem~3.2.4]{hancheolsen1984jordan}. In particular, the spectrum $\operatorname{sp}(a)$ of $a$ (equivalently, the range of $a$ under the identification of the unital JB subalgebra generated by $a$ and $1$ with $\mathcal{C}(X,\mathbb{R})$) is a nonempty compact subset of $\mathbb{R}$, with $\|a\|\leq 1$ if and only if $\operatorname{sp}(a)\subset[-1,1]$.
\end{theorem}

\begin{proposition}\label{prop:peirce_decomp}
Let $p$ be a projection in a unital JB algebra $J$. Then:
\begin{enumerate}
\item $J = J_1(p)\oplus J_{1/2}(p)\oplus J_0(p)$, where $J_\lambda(p)$ is the eigenspace of $T_p$ corresponding to eigenvalue $\lambda\in\{1,\frac{1}{2},0\}$~\cite[\S2.6.2]{hancheolsen1984jordan}. This is called the \emph{Peirce decomposition} relative to $p$.
\item $J_1(p)$ and $J_0(p)$ are Jordan subalgebras with $J_1(p)\circ J_0(p)=0$, and $J_1(p)\circ J_{1/2}(p)\subset J_{1/2}(p)$, $J_0(p)\circ J_{1/2}(p)\subset J_{1/2}(p)$~\cite[Lemma~2.6.3]{hancheolsen1984jordan}.
\item $U_p$ is a projection onto $J_1(p)$ and is positive (order-preserving)~\cite[Proposition~3.3.6]{hancheolsen1984jordan}.
\item For mutually orthogonal projections $p$ and $q$, $J_1(p)\circ J_1(q)=0$~\cite[\S2.6.2, Lemma~2.6.3, Theorem~2.6.5]{hancheolsen1984jordan}.
\item An element $a\in J$ operator commutes with $p$ if and only if $a\in J_1(p)\oplus J_0(p)$, in which case $U_p a = p\circ a$~\cite[Lemma~2.5.5]{hancheolsen1984jordan}.
\end{enumerate}
\end{proposition}

In $J = B(\mathcal{H})_{\mathrm{sa}}$, for any self-adjoint operator $a$ and any orthogonal projection $p$ with orthogonal complement $p^\perp := 1 - p$, writing $1 = p + p^\perp$ decomposes $a$ as
\[
a = pap + (pap^\perp + p^\perp a p) + p^\perp a p^\perp.
\]
Since $T_p x = \frac{1}{2}(px + xp)$, the three summands belong to the corresponding eigenspaces $J_1(p)$, $J_{1/2}(p)$, and $J_0(p)$, respectively. Thus $U_p a = pap$ is the projection onto $J_1(p)$, and item~(5) expresses that $a$ commutes with $p$ ($ap = pa$) if and only if its off-diagonal part vanishes, i.e., $a = pap + p^\perp a p^\perp$.

\begin{theorem}\label{thm:two_gen_commutativity}
Let $J$ be a unital JB algebra and $M$ be a unital JBW algebra.
\begin{enumerate}
\item The JB subalgebra generated by any two elements $x,y\in J$ and the unit $1$ is a JC algebra~\cite[Theorem~7.2.5]{hancheolsen1984jordan}.
\item Two elements $x,y\in J$ operator commute if and only if the unital JB subalgebra generated by $x,y$, and $1$ is associative~\cite[Theorems~3.12 and~3.13]{van2020commutativity}.
\item For any $x,y\in M$, if $y$ operator commutes with $x$, then $y$ operator commutes with every element of the weak$^*$-closed associative JBW subalgebra $W(x)$ generated by $x$ and $1$~\cite[Proposition~2.36, Theorem~3.12(c)]{van2020commutativity}.
\end{enumerate}
\end{theorem}

\begin{proposition}\label{prop:jbw_approx}
Any element $x$ of a unital JBW algebra $M$ can be approximated in norm within the associative JBW subalgebra $W(x)$ it generates by finite linear combinations of mutually orthogonal projections~\cite[Proposition~4.2.3]{hancheolsen1984jordan}.
\end{proposition}

A \emph{state} on a unital JB algebra $J$ is a positive linear functional $\varphi\colon J\to\mathbb{R}$ with $\varphi(1)=1$; a state on a JBW algebra $M$ is \emph{normal} if it belongs to the predual $M_*$.

\begin{proposition}\label{prop:state_norm}
Let $J$ be a unital JB algebra and $M$ be a unital JBW algebra.
\begin{enumerate}
\item For every state $\varphi$ on $J$ and every $h\in J$, $\varphi(h)^2\leq \varphi(h^2)$~\cite[Lemma~3.6.2(ii)]{hancheolsen1984jordan}.
\item For every state $\varphi$ on $J$ and all $x,y\in J$, $|\varphi(x\circ y)|^2\leq \varphi(x^2)\varphi(y^2)$~\cite[Lemma~3.6.2(i)]{hancheolsen1984jordan}.
\item For every $h\in M$, $\sup_{\varphi\text{ normal}}|\varphi(h)|=\|h\|$, where the supremum runs over all normal states $\varphi$ on $M$. Indeed, the predual unit ball is the convex hull of the normal states and their negatives, by the norm-additive decomposition of normal functionals and the order-unit norm~\cite[Propositions~3.3.10 and~4.5.3, Theorem~4.4.16]{hancheolsen1984jordan}.
\end{enumerate}
\end{proposition}

\begin{theorem}\label{thm:structure_theorem}
\begin{enumerate}
\item Every JBW algebra $M$ decomposes uniquely as a direct sum $M = M_{\mathrm{sp}}\oplus M_{\mathrm{ex}}$, where $M_{\mathrm{sp}}$ is a JW algebra and $M_{\mathrm{ex}}$ is a purely exceptional JBW algebra (allowing either summand to be $\{0\}$) (Definition~\ref{def:special_exceptional}; \cite[Theorem~3.9]{shultz1979normed}; \cite[Theorem~7.2.7]{hancheolsen1984jordan}). We call $M_{\mathrm{ex}}$ the \emph{purely exceptional summand}.
\item Every purely exceptional JBW algebra is unitally Jordan isomorphic to $\mathcal{C}(X,\allowbreak H_3(\mathbb{O}))$, the algebra of continuous functions on a hyperstonean space $X$ taking values in $H_3(\mathbb{O})$ (\cite[Theorem~3.9]{shultz1979normed}; \cite[Theorem~2.40]{van2020commutativity}). A Jordan algebra is \emph{formally real} if $x_1^2+\dots+x_n^2=0$ implies $x_1=\dots=x_n=0$, and \emph{simple} if its only ideals are $0$ and itself. Here $H_3(\mathbb{O})$ is the $27$-dimensional real simple Jordan algebra of $3\times 3$ Hermitian matrices over the octonions (Cayley numbers) $\mathbb{O}$, which is the unique finite-dimensional exceptional simple formally real Jordan algebra (\cite[pp.~30--31, 60--64]{jordan1934algebraic}; \cite[Corollary~2.8.5, Theorem~2.9.6]{hancheolsen1984jordan}). Its non-embeddability into the self-adjoint part of an associative algebra is attributed to Albert in~\cite[p.~64]{jordan1934algebraic}.
\item The rank of $H_3(\mathbb{O})$ (the maximum number of mutually orthogonal nonzero projections) is $3$~\cite[\S2.9]{hancheolsen1984jordan}. The diagonal matrix units $\varepsilon_{11}, \varepsilon_{22}, \varepsilon_{33}$ (with $1$ in the $(i,i)$-entry and $0$ elsewhere) form a concrete \emph{Jordan frame} decomposing its unit. Here, a Jordan frame is a finite family of mutually orthogonal nonzero minimal projections summing to $1$.
\end{enumerate}
\end{theorem}

\begin{proposition}\label{prop:finite_dim_jordan}
In every nonzero finite-dimensional formally real Jordan algebra $E$, there exists a Jordan frame consisting of mutually orthogonal nonzero minimal projections summing to $1$. Moreover, $E$ decomposes as a direct sum of simple ideals, and relative to a Jordan frame $\{p_i\}_{i=1}^m$ it admits the simultaneous Peirce decomposition
\[
E = \bigoplus_{i=1}^m \mathbb{R}p_i \oplus \bigoplus_{1\leq i<j\leq m} E_{ij},
\]
where $E_{ij} = E_{1/2}(p_i)\cap E_{1/2}(p_j)$, and every $x\in E_{ij}$ satisfies $x^2 = \lambda(p_i+p_j)$ for some $\lambda\geq 0$~\cite[Theorems~2.6.5 and~2.9.6, Lemma~2.9.4(ii)--(iv)]{hancheolsen1984jordan}. This decomposition simultaneously refines the single-projection Peirce decomposition of Proposition~\ref{prop:peirce_decomp} across the entire Jordan frame, and minimality ensures $E_1(p_i)=\mathbb{R}p_i$.
\end{proposition}

In the finite-dimensional Hilbert-space algebra $M_m(\mathbb{C})_{\mathrm{sa}}$, a Jordan frame $\{p_i\}_{i=1}^m$ is a complete family of mutually orthogonal rank-one projections (such as the diagonal matrix units). In the simultaneous Peirce decomposition, $\mathbb{R}p_i$ consists of the $(i,i)$ diagonal entries and $E_{ij} = E_{1/2}(p_i)\cap E_{1/2}(p_j)$ consists of the Hermitian off-diagonal blocks $p_i a p_j + p_j a p_i$.

Based on these fundamental facts, we establish the following lemmas on operator commutativity.

\begin{lemma}\label{lem:commutator_subalgebra}
For any element $x$ of a unital JBW algebra $M$, the commutant $\{x\}' := \{y\in M : [T_x, T_y]=0\}$ is a unital weak$^*$-closed Jordan subalgebra of $M$ (cf.~\cite[Proposition~2.35]{van2020commutativity} for Jordan subalgebras).
\end{lemma}

\begin{proof}
For a projection $p\in M$, Proposition~\ref{prop:peirce_decomp}(5) gives $\{p\}'=M_1(p)\oplus M_0(p)$. This is a Jordan subalgebra because the two Peirce subalgebras have zero mutual product by Proposition~\ref{prop:peirce_decomp}(2).

For a general element $x\in M$, Theorem~\ref{thm:two_gen_commutativity}(3) implies that every $y\in\{x\}'$ operator commutes with each projection in $W(x)$. Conversely, if $y$ operator commutes with every projection in $W(x)$, then norm approximation by finite linear combinations of projections (Proposition~\ref{prop:jbw_approx}) together with the norm continuity of $z\mapsto T_z$ yields $[T_x,T_y]=0$. Therefore,
\[
\{x\}' = \bigcap_{p\in W(x),\ p^2=p} \{p\}'.
\]
Since the Jordan product is separately weak$^*$-continuous~\cite[Corollary~4.1.6]{hancheolsen1984jordan}, each $\{p\}'$ is weak$^*$-closed, and hence their intersection $\{x\}'$ is weak$^*$-closed as well.
\end{proof}

\begin{lemma}\label{lem:jc_commutativity}
If two elements $a,b$ of a JC algebra $A\subset B(\mathcal{H})_{\mathrm{sa}}$ operator commute, then $ab=ba$ in $B(\mathcal{H})$ (\cite[Lemma~5.1]{hancheolsen1983structure}; \cite[Proposition~3.2]{van2020commutativity}).
\end{lemma}

\begin{proof}
Since $[T_a,T_b]z = \frac{1}{4}[[a,b],z] = 0$ for all $z\in A$ in $B(\mathcal{H})_{\mathrm{sa}}$, setting $z=a$ gives $[a,[a,b]]=0$. For $t\in\mathbb{R}$, define the one-parameter family $F(t) = e^{ita}be^{-ita}$. Differentiating yields $F'(t) = ie^{ita}[a,b]e^{-ita}$ and $F''(t) = -e^{ita}[a,[a,b]]e^{-ita} = 0$. Given $F(0)=b$ and $F'(0)=i[a,b]$, integrating twice shows that $F(t) = b + it[a,b]$ identically for all $t\in\mathbb{R}$. On the other hand, since $e^{ita}$ is unitary, $\|F(t)\| = \|b\|$ is constant in $t$. If $[a,b]\neq 0$, the triangle inequality gives
\[
\|b + it[a,b]\| \geq |t|\|[a,b]\| - \|b\|,
\]
whose right-hand side diverges as $|t|\to\infty$, contradicting the boundedness of $\|F(t)\|$. Hence $[a,b]=0$.\footnote{By Kleinecke's theorem~\cite{kleinecke1957operator}, $[a,[a,b]]=0$ implies that $[a,b]$ is quasinilpotent ($\lim_{n\to\infty}\|[a,b]^n\|^{1/n}=0$). Since $a,b\in B(\mathcal{H})_{\mathrm{sa}}$, $[a,b]$ is skew-adjoint (and hence normal), so $[a,b]=0$ follows immediately.}
\end{proof}

\begin{definition}\label{def:enveloping_algebra}
Let $\mathcal{H}$ be a complex Hilbert space, and let $A\subset B(\mathcal{H})_{\mathrm{sa}}$ be a unital JC or JW algebra containing the identity operator $1_{\mathcal{H}}$ of $B(\mathcal{H})$.
\begin{itemize}
\item[(i)] When $A$ is a JC algebra, the norm-closed $C^*$-subalgebra of $B(\mathcal{H})$ generated by $A$ is called the \emph{enveloping $C^*$-algebra} of $A$ and denoted $C^*(A)$~\cite[\S7.1]{hancheolsen1984jordan}. In this case, $A$ is a norm-closed Jordan subalgebra of $C^*(A)_{\mathrm{sa}}$, and its Jordan product coincides with $a\circ b = \frac{1}{2}(ab+ba)$ in $C^*(A)$.
\item[(ii)] When $A$ is a JW algebra, the weak$^*$-closed (ultraweakly closed) von Neumann subalgebra of $B(\mathcal{H})$ generated by $A$ (namely the double commutant $A''$) is called the \emph{enveloping von Neumann algebra} (or \emph{enveloping $W^*$-algebra}, or simply the \emph{enveloping algebra}) of $A$ and denoted $W^*(A)$~\cite[\S7.1--7.3]{hancheolsen1984jordan}. This should not be confused with the universal enveloping von Neumann algebra of an abstract JBW algebra in~\cite[\S7.1]{hancheolsen1984jordan}. In this case, $A$ is a weak$^*$-closed Jordan subalgebra of $W^*(A)_{\mathrm{sa}}$, and its Jordan product coincides with $a\circ b = \frac{1}{2}(ab+ba)$ in $W^*(A)$.
\item[(iii)] A unital Jordan homomorphism from a unital JB algebra $J$ into $B(\mathcal{H})_{\mathrm{sa}}$ (or into the self-adjoint part of a unital $C^*$-algebra) is called a \emph{special representation} of $J$~\cite[\S7.1]{hancheolsen1984jordan}.
\end{itemize}
\end{definition}

Hereafter, for JC and JW algebras (or special representations), the associative product, the commutator $[a,b]=ab-ba$, and the adjoint $a^*$ are always taken inside the enveloping $C^*$- or von Neumann algebra.

\begin{definition}\label{def:local_commutativity}
Let $a_1,a_2,b_1,b_2$ be elements of a unital JB algebra $J$. We say that the quadruple $(a_1,a_2,b_1,b_2)$ is \emph{locally operator-commuting} if
\begin{equation}\label{eq:local_commutativity}
[T_{a_i}, T_{b_j}] = 0 \qquad \text{for all } i,j\in\{1,2\}.
\end{equation}
Define the \emph{CHSH operator} by
\begin{equation}\label{eq:B_def}
B := a_1\circ(b_1+b_2) + a_2\circ(b_1-b_2) \in J,
\end{equation}
and for a state $\varphi$ on $J$, define the \emph{Bell--CHSH correlation value} by
\begin{equation}\label{eq:R_varphi_def}
R_\varphi := \frac{1}{2}|\varphi(B)|.
\end{equation}
In particular, when $(a_1,a_2,b_1,b_2)$ consists of contractions ($\|a_i\|\leq 1$, $\|b_j\|\leq 1$) satisfying local operator commutativity, we say that the Bell--CHSH inequality is \emph{violated} in the state $\varphi$ if $R_\varphi > 1$.
\end{definition}

For a locally operator-commuting quadruple of contractions, fix a pair of settings $(i,j)$. The effects $e_{i,s}:=(1+s a_i)/2$ and $f_{j,t}:=(1+t b_j)/2$ describe outcomes $s,t\in\{-1,1\}$. The joint outcome probabilities in the state $\varphi$ are
\[
p(s,t\mid i,j) := \varphi(e_{i,s}\circ f_{j,t}).
\]
The two effects are positive elements of the associative JB subalgebra generated by $a_i,b_j,$ and $1$ (Theorem~\ref{thm:two_gen_commutativity}(2)). Their Jordan product is therefore positive. Since $\sum_s e_{i,s}=\sum_t f_{j,t}=1$, the four probabilities sum to one. Their marginals are $\sum_t p(s,t\mid i,j)=\varphi(e_{i,s})$ and $\sum_s p(s,t\mid i,j)=\varphi(f_{j,t})$, each independent of the other side's setting. Hence these joint distributions satisfy the no-signalling condition. By bilinearity,
\[
\sum_{s,t} st\,p(s,t\mid i,j)=\varphi(a_i\circ b_j).
\]
Thus $R_\varphi$ in~\eqref{eq:R_varphi_def} is half the absolute value of the CHSH combination of these four binary correlations.

In $B(\mathcal{H})_{\mathrm{sa}}$ (or any JW algebra), local operator commutativity~\eqref{eq:local_commutativity} is equivalent to $a_i b_j = b_j a_i$ by Lemma~\ref{lem:jc_commutativity}. Hence $a_i\circ b_j = a_i b_j$, and~\eqref{eq:B_def} reduces to the standard CHSH operator $B = a_1(b_1+b_2) + a_2(b_1-b_2)$ (or $a_1\otimes(b_1+b_2) + a_2\otimes(b_1-b_2)$ on a tensor product $\mathcal{H}_1\otimes\mathcal{H}_2$). Under this normalization, classical (associative) JB algebras and local hidden-variable models satisfy $R_\varphi\leq 1$ (corresponding to $|\varphi(B)|\leq 2$), whereas the maximal quantum value is $\sqrt{2}$.

Lemma~\ref{lem:commutator_subalgebra} yields the following immediate corollary.

\begin{corollary}\label{cor:subalgebra_commutativity}
Let $a_1,a_2,b_1,b_2$ be elements of a unital JBW algebra $M$, and let $A_a$ and $A_b$ be the JBW subalgebras (weak$^*$-closed Jordan subalgebras) generated by $\{a_1,a_2,1\}$ and $\{b_1,b_2,1\}$, respectively. If~\eqref{eq:local_commutativity} holds, then $[T_h, T_k] = 0$ for all $h\in A_a$ and $k\in A_b$. (The same conclusion holds for the norm-closed JB subalgebras generated by $\{a_1,a_2,1\}$ and $\{b_1,b_2,1\}$.)
\end{corollary}

\begin{proof}
By Lemma~\ref{lem:commutator_subalgebra}, $\{b_j\}'$ is a weak$^*$-closed (and hence also norm-closed) Jordan subalgebra containing $a_1,a_2,1$, so it contains $A_a$ (as well as the norm-closed JB subalgebra generated by $\{a_1,a_2,1\}$). For any $h\in A_a$, Lemma~\ref{lem:commutator_subalgebra} again shows that $\{h\}'$ is a weak$^*$-closed Jordan subalgebra containing $b_1,b_2,1$, so it contains $A_b$.
\end{proof}

\begin{definition}\label{def:schlieder_property}
Let $a_1,a_2,b_1,b_2$ be elements of a unital JBW algebra $M$, and let $N_a$ and $N_b$ be the norm-closed Jordan subalgebras generated by $\{a_1,a_2,1\}$ and $\{b_1,b_2,1\}$, respectively. The pair $(N_a,N_b)$ is said to satisfy the \emph{Schlieder property} if for all $h\in N_a$ and $k\in N_b$, $h\neq 0$ and $k\neq 0$ imply $h\circ k\neq 0$.
\end{definition}

The Schlieder property originates in the work of Schlieder~\cite[(d)--(e), p.~219; \S3, pp.~222--224]{schlieder1969einige}, who derived $E_1 E_2\neq 0$ for nonzero local projections from the relativistic postulates of algebraic quantum field theory and identified it as a necessary condition for statistical independence of spacelike separated regions. For commuting $C^*$-subalgebras, Roos~\cite[Theorem~1, pp.~238--239; Lemma~3, p.~243; eq.~(9), pp.~244--245]{roos1970independence} proved that this condition is also sufficient for $C^*$-independence. Here $C^*$-independence means that arbitrary pairs of local states extend to a global state, including product-state extensions. Subsequently, Florig and Summers~\cite[Theorem~1, p.~1319; Propositions~2 and~3, pp.~1319--1320]{florig1997statistical} established the equivalence of $C^*$-independence with norm multiplicativity $\|hk\|=\|h\|\|k\|$. Summers~\cite[Theorem~3.2, p.~208]{summers1990independence} characterized $C^*$-independence of commuting subalgebras by the existence of a common product extension of every pair of partial states. 

In the Jordan algebraic setting, Hamhalter~\cite[Theorem~11.4.1, p.~377]{hamhalter2003quantum} proved that for mutually operator-commuting JB subalgebras, the Schlieder property (S-independence, $h\circ k\neq 0$ for nonzero $h,k$) is equivalent to simultaneous state extendability; see also Hamhalter and Sobot\'{\i}kov\'a~\cite[p.~337]{hamhalter2016bell} for the definition of S-independence. Section~\ref{main-theorem-section} proves directly that the Schlieder property is equivalent to norm multiplicativity $\|h\circ k\|=\|h\|\|k\|$ for the norm-closed local subalgebras of Definition~\ref{def:schlieder_property}.

\section{Measure of Noncommutativity}\label{noncommutativity-measures-section}

We now rewrite Jordan's commutator-square identity~\cite[eq.~(3), p.~286]{jordan1933multiplikation}, quoted in Section~\ref{introduction-section}, in modern Jordan-algebraic notation. Below, $a$ and $b$ stand for Jordan's quantities $A$ and $B$, which keeps the letter $B$ free for the CHSH operator. In equation~(1) Jordan writes $AB+BA=2(A\circ B)$ in our notation, and in equation~(4) he introduces the normalized product (written $a\cdot b$ in~\cite{jordan1933multiplikation}, denoted $a\circ b$ here) under the name \emph{Quasimultiplikation}. In Jordan's equation~(3), the nested symmetrized products contribute $-4a\circ(a\circ b^2)$ and $-4b\circ(b\circ a^2)$, and $2(A^2 B^2+B^2 A^2)$ contributes $4a^2\circ b^2$. With $U_a(b^2)=2a\circ(a\circ b^2)-a^2\circ b^2$, the result is $-C(a,b)$ in~\eqref{eq:measure_C}. Jordan's remark about simultaneous measurement accuracy motivates the historical interpretation. The polynomial and its CHSH bounds below concern algebraic noncommutativity and use no model of measurement error or optimization over joint measurements.

\begin{definition}\label{def:measure_C}
For any two elements $a,b$ of a real Jordan algebra, define
\begin{equation}\label{eq:measure_C}
C(a,b) := 2\{U_a(b^2)+U_b(a^2)\} - 4(a\circ b)^2.
\end{equation}
\end{definition}

\begin{proposition}\label{prop:measure_properties}
Let $J$ be a unital JB algebra, let $a,b\in J$, and let $C(a,b)$ be as in Definition~\ref{def:measure_C}. Then:
\begin{enumerate}
\item In any special representation $\pi$ of $J$ (Definition~\ref{def:enveloping_algebra}(iii)), $\pi(C(a,b)) = [\pi(a),\allowbreak\pi(b)]^*\allowbreak[\pi(a),\pi(b)] = -[\pi(a),\pi(b)]^2$; in particular, when $J$ is a JC algebra, $C(a,b) = [a,b]^*[a,b] = -[a,b]^2$.
\item $C(a,b)\geq 0$ for all $a,b\in J$.
\item $C(a,b)=0$ if and only if $a$ and $b$ operator commute ($[T_a,T_b]=0$).
\item If $a$ and $b$ are contractions ($\|a\|\leq 1$, $\|b\|\leq 1$), then $0\leq C(a,b)\leq 4\cdot 1$, and this upper bound is sharp.
\item If $e,f\in J$ are projections ($e^2=e$, $f^2=f$), then $C(e,f) = (1-e)\circ U_f e + (1-f)\circ U_e f$.
\end{enumerate}
\end{proposition}

\begin{proof}
\begin{enumerate}
\item Let $\pi$ be a special representation of $J$ (Definition~\ref{def:enveloping_algebra}(iii)), and write $x=\pi(a)$ and $y=\pi(b)$ in the target unital $C^*$-algebra. Because $\pi$ is a unital Jordan homomorphism, it preserves the Jordan product and the quadratic operators $U_a,U_b$, so $\pi(C(a,b)) = 2\{U_x(y^2)+U_y(x^2)\} - 4(x\circ y)^2$. Expanding in the associative product, where $U_x z = xzx$ and $x\circ y = \frac{1}{2}(xy+yx)$, gives
\begin{align*}
4(x\circ y)^2 &= xyxy + xy^2x + yx^2y + yxyx, \\
\pi(C(a,b)) &= xy^2x + yx^2y - xyxy - yxyx \\
&= (yx-xy)(xy-yx) = [x,y]^*[x,y] = -[x,y]^2,
\end{align*}
since $x$ and $y$ are self-adjoint. In particular, when $J$ is a JC algebra, taking $\pi$ to be the inclusion map yields $C(a,b) = [a,b]^*[a,b] = -[a,b]^2$.
\item Let $A_{a,b}$ be the JB subalgebra generated by $a,b$, and $1$. By Theorem~\ref{thm:two_gen_commutativity}(1), $A_{a,b}$ is a JC algebra. Then $C(a,b)\in A_{a,b}$, and in its enveloping $C^*$-algebra $C^*(A_{a,b})$ we have $C(a,b) = [a,b]^*[a,b]\geq 0$ by (1). Because the unital JB subalgebra generated by $C(a,b)$ and $1$ coincides with the self-adjoint part of the $C^*$-subalgebra generated by $C(a,b)$ and $1$ (cf.\ Theorem~\ref{thm:associative_jb} and~\cite[Theorem~3.2.4]{hancheolsen1984jordan}), the spectrum of $C(a,b)$ in $A_{a,b}$ coincides with its spectrum in $C^*(A_{a,b})$. Hence $C(a,b)$ has nonnegative spectrum in $A_{a,b}$, admits a square root in $A_{a,b}$ via continuous functional calculus~\cite[Theorem~3.2.4]{hancheolsen1984jordan}, and is therefore a square in $A_{a,b}$. Because squares in $A_{a,b}$ remain positive in $J$~\cite[\S3.3.3]{hancheolsen1984jordan}, it follows that $C(a,b)\geq 0$.
\item If $C(a,b)=0$, then in the enveloping $C^*$-algebra $C^*(A_{a,b})$ we have $[a,b]^*[a,b]=0$, so $ab=ba$; thus $A_{a,b}$ is associative and $a,b$ operator commute by Theorem~\ref{thm:two_gen_commutativity}(2). Conversely, if $a$ and $b$ operator commute, then $A_{a,b}$ is associative by Theorem~\ref{thm:two_gen_commutativity}(2), so $U_a(b^2) = U_b(a^2) = (a\circ b)^2 = a^2\circ b^2$ and hence $C(a,b) = 0$.
\item If $\|a\|\leq 1$ and $\|b\|\leq 1$, then $\|[a,b]\|\leq 2$, so in the enveloping $C^*$-algebra of $A_{a,b}$ we have $[a,b]^*[a,b]\leq \|[a,b]\|^2\cdot 1 \leq 4\cdot 1$. Since $A_{a,b}$ is a unital subalgebra, the same spectral argument as in item~(2) yields $0\leq C(a,b)\leq 4\cdot 1$ in the positive order of $J$. Moreover, the Pauli matrices $a=\sigma_x$ and $b=\sigma_z$ in $M_2(\mathbb{C})_{\mathrm{sa}}$ satisfy $a^2=b^2=1$ and $ab=-ba$, where $ab$ is the associative matrix product. Then $a\circ b=0$ and $[a,b]=2ab$, and $(ab)^2=-a^2b^2=-1$. By item~(1), $C(a,b)=-[a,b]^2=-4(ab)^2=4\cdot 1$, so the bound $4\cdot 1$ is sharp.
\item By Theorem~\ref{thm:two_gen_commutativity}(1), the JB subalgebra generated by $e,f$, and $1$ is a JC algebra. Expanding in the enveloping $C^*$-algebra of this JC subalgebra using the associative product gives $(1-e)\circ U_f e = fef - \frac{1}{2}(efef+fefe)$ and $(1-f)\circ U_e f = efe - \frac{1}{2}(fefe+efef)$, whose sum equals $ef^2e + fe^2f - efef - fefe = C(e,f)$. \qedhere
\end{enumerate}
\end{proof}

For projections $e,f$, Kitajima~\cite[p.~1184]{kitajima2013epr} used the state-dependent condition $\omega(|[e,f]|^2)>0$ in von Neumann algebras to define incommensurable pairs in EPR states. In JB algebras, Hamhalter and Sobot\'{\i}kov\'a~\cite[Definition~2, pp.~343--344]{hamhalter2016bell} introduced the intrinsic element $C(e,f) = (1-e)\circ U_f e + (1-f)\circ U_e f$ (equal to $efe + fef - efef - fefe = |[e,f]|^2 \geq 0$ in a special representation) and used $\omega(C(e,f))>0$ to define EPR states across operator-commuting subalgebras~\cite[Definition~3, p.~344]{hamhalter2016bell}. By Proposition~\ref{prop:measure_properties}(5), $C(a,b)$ generalizes the quantity introduced by Hamhalter and Sobot\'{\i}kov\'a for projections to arbitrary elements $a,b\in J$. Moreover, Proposition~\ref{prop:measure_properties} extends nonnegativity $C(a,b)\geq 0$ to arbitrary elements, establishes the operator-commutativity characterization in item~(3), and obtains the sharp contraction bound~$4\cdot 1$ in item~(4).

\section{Square of the CHSH Operator and Positive Decomposition of the Defect}\label{CHSH-square-section}

For a locally operator-commuting quadruple in a unital JB algebra, the square of the CHSH operator takes the form $B^2=4\cdot 1-D-K_J$. For contractions, $D$ is a sum of positive terms involving the local unsharpness operators. It vanishes when all four observables are symmetries.

\begin{lemma}\label{lem:JB_side_commutativity}
Let $J$ be a unital JB algebra and let $a_1,a_2,b_1,b_2\in J$ satisfy local operator commutativity~\eqref{eq:local_commutativity}. Then the norm-closed Jordan subalgebras of $J$ generated by $\{a_1,a_2,1\}$ and by $\{b_1,b_2,1\}$ are mutually operator-commuting in $J$.
\end{lemma}

\begin{proof}
For $x\in J$, let $J(x)$ be the norm-closed Jordan subalgebra generated by $x$ and $1$. For a subset $S\subseteq J$, write $S'$ for the set of elements that operator commute in $J$ with every element of $S$. If $y\in\{x\}'$, the JB subalgebra generated by $x,y$, and $1$ consists of mutually operator-commuting elements by~\cite[Theorem~3.13(c)]{van2020commutativity}. Thus $y$ operator commutes with every element of $J(x)$. Conversely, $x\in J(x)$, so $J(x)'\subseteq\{x\}'$. Therefore $\{x\}'=J(x)'$, which is a JB subalgebra by~\cite[Proposition~2.35]{van2020commutativity}.

Let $N_a$ and $N_b$ denote the two norm-closed subalgebras in the statement. By~\eqref{eq:local_commutativity}, each $\{b_j\}'$ contains $a_1,a_2,1$ and hence $N_a$. For each $h\in N_a$, the commutant $\{h\}'$ then contains $b_1,b_2,1$ and hence $N_b$.
\end{proof}

For brevity, we set
\begin{equation}\label{eq:C_def}
C_a := C(a_1, a_2), \qquad C_b := C(b_1, b_2),
\end{equation}
and denote the sum and difference on the $b$-side by
\begin{equation}\label{eq:u_v_def}
u := b_1+b_2, \qquad v := b_1-b_2.
\end{equation}

Define two Jordan polynomials by
\begin{align}
S &:= a_1^2\circ u^2 + a_2^2\circ v^2 + 2(a_1\circ a_2)\circ(u\circ v),\label{eq:S_def}\\
K_J &:= 2\{(a_1\circ b_1)\circ(a_2\circ b_2) - (a_1\circ b_2)\circ(a_2\circ b_1)\}.\label{eq:KJ_def}
\end{align}

\begin{lemma}\label{lem:B2_TK}
Let $J$ be a unital JB algebra and let $a_1,a_2,b_1,b_2\in J$ be a locally operator-commuting quadruple~\eqref{eq:local_commutativity}. With $B$, $S$, and $K_J$ as in~\eqref{eq:B_def}, \eqref{eq:S_def}, and~\eqref{eq:KJ_def}, we have $B^2=S-K_J$. If $J$ is a JW algebra, then in $W=W^*(J)$ we have
\begin{equation}\label{eq:K_def}
K := [a_1,a_2][b_1,b_2] = K_J.
\end{equation}
In this case,
\begin{equation}\label{eq:B2_TK}
K_J^2=C_a\circ C_b,\qquad |K_J|:=(K_J^2)^{1/2}=(C_a\circ C_b)^{1/2}.
\end{equation}
\end{lemma}

\begin{proof}
Let $\xi_1,\xi_2$ belong to the $a$-side subalgebra and $\eta_1,\eta_2$ to the $b$-side subalgebra. For all $s,t\in\mathbb{R}$, the elements $x=\xi_1+t\xi_2$ and $y=\eta_1+s\eta_2$ operator commute by Lemma~\ref{lem:JB_side_commutativity}. They generate an associative JB subalgebra by Theorem~\ref{thm:two_gen_commutativity}(2), so $(x\circ y)^2=x^2\circ y^2$. Comparing coefficients of $st$ and dividing by $2$ gives
\[
(\xi_1\circ\eta_1)\circ(\xi_2\circ\eta_2)+(\xi_1\circ\eta_2)\circ(\xi_2\circ\eta_1)=2(\xi_1\circ\xi_2)\circ(\eta_1\circ\eta_2).
\]
The same identity appears in Jordan's direct-product construction~\cite[eqs.~(13)--(14), p.~289]{jordan1933multiplikation}. Here it follows from mutual operator commutativity of the two subalgebras in a JB algebra.

Take $(\xi_1,\xi_2,\eta_1,\eta_2)=(a_1,a_2,u,v)$ and write $\kappa_1=(a_1\circ u)\circ(a_2\circ v)$ and $\kappa_2=(a_1\circ v)\circ(a_2\circ u)$. The polarized identity gives 
\[ \kappa_1+\kappa_2=2(a_1\circ a_2)\circ(u\circ v). \]
Substituting $u=b_1+b_2$ and $v=b_1-b_2$ gives
\begin{align*}
\kappa_1-\kappa_2
&= (a_1\circ b_1+a_1\circ b_2)\circ(a_2\circ b_1-a_2\circ b_2)\\
&\quad -(a_1\circ b_1-a_1\circ b_2)\circ(a_2\circ b_1+a_2\circ b_2)\\
&= \bigl\{(a_1\circ b_1)\circ(a_2\circ b_1)-(a_1\circ b_1)\circ(a_2\circ b_2)\\
&\qquad +(a_1\circ b_2)\circ(a_2\circ b_1)-(a_1\circ b_2)\circ(a_2\circ b_2)\bigr\}\\
&\quad -\bigl\{(a_1\circ b_1)\circ(a_2\circ b_1)+(a_1\circ b_1)\circ(a_2\circ b_2)\\
&\qquad -(a_1\circ b_2)\circ(a_2\circ b_1)-(a_1\circ b_2)\circ(a_2\circ b_2)\bigr\}\\
&= 2\{(a_1\circ b_2)\circ(a_2\circ b_1)-(a_1\circ b_1)\circ(a_2\circ b_2)\}
= -K_J.
\end{align*}
Adding the two identities gives 
\[ 2\kappa_1=2(a_1\circ a_2)\circ(u\circ v)-K_J. \]

Since $a_1$ and $u$ operator commute, they generate an associative JB subalgebra by Theorem~\ref{thm:two_gen_commutativity}(2), so $(a_1\circ u)^2=a_1^2\circ u^2$. Similarly $(a_2\circ v)^2=a_2^2\circ v^2$. Since $B^2=2(a_1\circ u)\circ(a_2\circ v)+(a_1 \circ u)^2 + (a_2 \circ v)^2$, we obtain $B^2=S-K_J$.

For a JW algebra, Lemma~\ref{lem:jc_commutativity} gives $[a_i,b_j]=0$ in $W$, so $a_i\circ b_j=a_ib_j$ for all $i,j\in\{1,2\}$. Expanding the outer Jordan products in~\eqref{eq:KJ_def} via $2(x\circ y)=xy+yx$ and commuting the $a$-factors to the left of the $b$-factors yields
\begin{align*}
K_J &= (a_1a_2b_1b_2+a_2a_1b_2b_1)-(a_1a_2b_2b_1+a_2a_1b_1b_2)\\
    &= a_1a_2(b_1b_2-b_2b_1)+a_2a_1(b_2b_1-b_1b_2)\\
    &= (a_1a_2-a_2a_1)(b_1b_2-b_2b_1)=K.
\end{align*}
Since each $a_i$ commutes with each $b_j$ in $W$, the commutator $[a_1,a_2]$ commutes with $b_1$ and $b_2$, and hence with $[b_1,b_2]$. Thus the local commutators commute with each other. By Proposition~\ref{prop:measure_properties}(1), their squares are $-C_a$ and $-C_b$, so $K_J^2=C_aC_b=C_a\circ C_b$. Continuous functional calculus gives the stated modulus in $J$.
\end{proof}

The term $K_J$ is the signed cross term in the square identity.

For symmetries ($a_i^2=b_j^2=1$), we have $u\circ v=0$ and $u^2+v^2=4\cdot 1$, so $S=4\cdot 1$. Using this value as a reference, define
\begin{equation}\label{eq:D_def}
D:=4\cdot 1-S,
\end{equation}
and write
\begin{equation}\label{eq:B2_DK}
B^2=4\cdot 1-D-K_J.
\end{equation}
For general contractions, Proposition~\ref{prop:defect_decomposition} identifies how the departure from sharpness of the local observables contributes to $D$.

\begin{proposition}\label{prop:defect_decomposition}
Let $J$ be a unital JB algebra and let $a_1,a_2,b_1,b_2\in J$ be locally operator-commuting contractions. Put $\bar a_i=1-a_i^2$, $\bar b_j=1-b_j^2$, and $\theta=\bar b_1+\bar b_2$. Then
\begin{equation}\label{eq:defect_decomposition}
\begin{aligned}
D = 4\cdot 1-S
&=\bar a_1\circ(u^2+\theta)+\bar a_2\circ(v^2+\theta)\\
&\quad+\bar b_1\circ(a_1+a_2)^2+\bar b_2\circ(a_1-a_2)^2
\geq 0.
\end{aligned}
\end{equation}
\end{proposition}

\begin{proof}
Since $u^2+v^2+2\theta=4\cdot 1$, the first two summands in~\eqref{eq:defect_decomposition} add up to
\[
4\cdot 1-a_1^2\circ u^2-a_2^2\circ v^2-(a_1^2+a_2^2)\circ\theta.
\]
Expanding $(a_1\pm a_2)^2$ and using $\bar b_1-\bar b_2=-u\circ v$, the last two summands add up to
\[
(a_1^2+a_2^2)\circ\theta-2(a_1\circ a_2)\circ(u\circ v).
\]
The terms containing $\theta$ cancel, leaving $4\cdot 1-S$. Each summand is a Jordan product $x\circ y$ of two positive elements $x$ and $y$ from opposite sides. The factors $u^2+\theta$ and $v^2+\theta$ are positive because the positive elements of $J$ form a convex cone~\cite[Lemma~3.3.7]{hancheolsen1984jordan}. By Lemma~\ref{lem:JB_side_commutativity}, $x$ and $y$ operator commute, so the JB subalgebra generated by $x$, $y$, and $1$ is associative by Theorem~\ref{thm:two_gen_commutativity}(2). Since $\operatorname{sp}(x)$ and $\operatorname{sp}(y)$ lie in $[0,\infty)$, continuous functional calculus (Theorem~\ref{thm:associative_jb}) gives square roots $x^{1/2}$ and $y^{1/2}$ in this subalgebra. Hence $x\circ y=(x^{1/2}\circ y^{1/2})^2$ is a square in $J$ and therefore positive. The sum $D$ of the four positive summands is positive by convexity of the positive cone.
\end{proof}

\section{Associative Sides and the Exceptional Summand}\label{exceptional-jordan-algebras-section}

The identity $B^2=S-K_J$ holds on both summands of a JBW algebra. We now show that $K_J=0$ and $\|B\|\leq 2$ on the purely exceptional summand $M_{\mathrm{ex}}$ by reducing to the case in which one side is associative.

\begin{lemma}\label{lem:central_product}
Let $M$ be a unital JBW algebra and let $n_1,n_2,x_1,x_2\in M$. Suppose that $n_1,n_2$ operator commute and that each $n_i$ operator commutes with each $x_j$. Then
\begin{equation}\label{eq:central_product}
(n_1\circ x_1)\circ(n_2\circ x_2)=(n_1\circ n_2)\circ(x_1\circ x_2).
\end{equation}
In particular, $(n\circ x)^2=n^2\circ x^2$ whenever $n$ and $x$ operator commute.
\end{lemma}

\begin{proof}
By Lemma~\ref{lem:commutator_subalgebra}, $\{n_1\}'$ is a Jordan subalgebra containing $n_2,x_1,x_2$, so $y:=n_2\circ x_2$ and $w:=x_1\circ x_2$ operator commute with $n_1$. Then $(n_1\circ x_1)\circ y=T_yT_{n_1}x_1=T_{n_1}T_yx_1=n_1\circ\bigl(x_1\circ(n_2\circ x_2)\bigr)$. Since $n_2$ operator commutes with $x_1$, $x_1\circ(n_2\circ x_2)=T_{x_1}T_{n_2}x_2=T_{n_2}T_{x_1}x_2=n_2\circ w$. Hence the left-hand side of~\eqref{eq:central_product} is $n_1\circ(n_2\circ w)$. Finally, the associator satisfies $(n_1\circ n_2)\circ w-n_1\circ(n_2\circ w)=w\circ(n_1\circ n_2)-n_1\circ(w\circ n_2)=-[T_{n_1},T_w]\,n_2=0$ because $n_1$ operator commutes with $w$.
\end{proof}

\begin{proposition}\label{prop:associative_jordan_poly}
Let $M$ be a unital JBW algebra and let $a_1,a_2,b_1,b_2\in M$ satisfy local operator commutativity~\eqref{eq:local_commutativity}. Suppose that $[T_{a_1},T_{a_2}]=0$ or $[T_{b_1},T_{b_2}]=0$ (in particular, this holds if $a_1,a_2$ or $b_1,b_2$ lie in an associative JBW subalgebra of $M$). Then, for $S$ and $K_J$ defined in~\eqref{eq:S_def} and~\eqref{eq:KJ_def} (with $u=b_1+b_2$ and $v=b_1-b_2$ as in~\eqref{eq:u_v_def}), we have $K_J = 0$ and $B^2 = S$.
\end{proposition}

\begin{proof}
If $a_1,a_2$ lie in an associative JBW subalgebra, then $[T_{a_1},T_{a_2}]=0$ by Theorem~\ref{thm:two_gen_commutativity}(2). Whenever $[T_{a_1},T_{a_2}]=0$, applying Lemma~\ref{lem:central_product} with $(n_1,n_2)=(a_1,a_2)$ to $(x_1,x_2)=(b_1,b_2)$ and $(x_1,x_2)=(b_2,b_1)$ yields
\begin{align*}
(a_1\circ b_1)\circ(a_2\circ b_2) &= (a_1\circ a_2)\circ(b_1\circ b_2),\\
(a_1\circ b_2)\circ(a_2\circ b_1) &= (a_1\circ a_2)\circ(b_2\circ b_1) = (a_1\circ a_2)\circ(b_1\circ b_2),
\end{align*}
so $K_J=0$. When $[T_{b_1},T_{b_2}]=0$, applying Lemma~\ref{lem:central_product} with $(n_1,n_2)=(b_1,b_2)$ and using commutativity of $\circ$ yields the same identities and $K_J=0$. In either case, Lemma~\ref{lem:B2_TK} gives $B^2=S$.
\end{proof}

\begin{proposition}\label{prop:associative_side_bound}
Let $M$ be a unital JBW algebra, and let $a_1,a_2,b_1,b_2\in M$ be contractions ($\|a_i\|\leq 1$, $\|b_j\|\leq 1$) satisfying local operator commutativity~\eqref{eq:local_commutativity}. Suppose that $b_1$ and $b_2$ operator commute ($[T_{b_1},T_{b_2}]=0$). Then the CHSH operator $B$ in~\eqref{eq:B_def} satisfies $\|B\|\leq 2$. Moreover, if all four elements are symmetries ($a_i^2 = b_j^2 = 1$), then $B^2 = 4\cdot 1$. The analogous statements hold when the $a$-side is associative ($[T_{a_1},T_{a_2}]=0$).
\end{proposition}

\begin{proof}
Under either $[T_{b_1},T_{b_2}]=0$ or $[T_{a_1},T_{a_2}]=0$, Proposition~\ref{prop:associative_jordan_poly} gives $K_J=0$ and $B^2=S$. Combining this with Proposition~\ref{prop:defect_decomposition} gives $0\leq B^2=4\cdot 1-D\leq 4\cdot 1$, so $\|B\|^2=\|B^2\|\leq 4$, i.e., $\|B\|\leq 2$. If all four elements are symmetries, then the local defects $\bar a_i=1-a_i^2$ and $\bar b_j=1-b_j^2$ in~\eqref{eq:defect_decomposition} vanish, whence $D=0$ and $B^2=4\cdot 1$.
\end{proof}

For the corresponding bound with a classical subsystem in the framework of correlation dualities, see Summers and Werner~\cite[\S II, proof of Theorem~2.1(3a), p.~2442]{summers1987bell}.

\begin{lemma}\label{lem:rank3_associative}
Let $E$ be a finite-dimensional formally real Jordan algebra of rank at most $3$. If $P$ and $Q$ are unital subalgebras of $E$ sharing the unit $1$ of $E$ such that every element of $P$ operator commutes in $E$ with every element of $Q$, then at least one of $P$ and $Q$ is associative.
\end{lemma}

\begin{proof}
Suppose that $P$ is non-associative. As a subalgebra of $E$, $P$ is itself a finite-dimensional formally real Jordan algebra, so we may choose a Jordan frame $p_1,\dots,p_m$ of $P$. Since $P$ is non-associative, we must have $m\geq 2$ (for $m=1$, $P=\mathbb{R}p_1$ is associative), and by Proposition~\ref{prop:finite_dim_jordan} at least one off-diagonal Peirce space $P_{ij}$ ($1\leq i<j\leq m$) is nonzero, since otherwise $P$ would equal the associative algebra $\bigoplus_i\mathbb{R}p_i$. Relabel the frame so that $P_{12}\neq 0$. Choose $0\neq x\in P_{12}$. The same proposition gives $x^2=\lambda(p_1+p_2)$, where $\lambda>0$ by formal reality. Set $h=\lambda^{-1/2}x$. Then $h^2=p_1+p_2=:q$ and $p_i\circ h=\frac{1}{2} h$ for $i=1,2$. 

Let $r = 1 - q$, where $1$ is the unit of $E$ (and of $P$). Since $q$ is a projection, $r$ is its orthogonal complement, satisfying $r^2 = r$ and $r\circ p_i = 0$ ($i=1,2$); in addition, $q\circ h = (p_1+p_2)\circ h = \frac{1}{2}h + \frac{1}{2}h = h$, whence $r\circ h = (1 - q)\circ h = h - q\circ h = 0$. Let $w = h + r$. Then $w\in P$ and $w^2 = h^2 + 2h\circ r + r^2 = q + r = 1$, so $w$ is a symmetry. Moreover, since $h^2 = q$ and $r\circ h = 0$, we have $w\circ h = (h + r)\circ h = h^2 + r\circ h = q$, while $r\circ p_1 = 0$ gives $w\circ p_1 = \frac{1}{2}h$. Consequently, $U_w p_1 = 2w\circ(w\circ p_1) - w^2\circ p_1 = w\circ h - p_1 = q - p_1 = p_2$, and similarly $U_w p_2 = p_1$.

Because $w$ is a symmetry, $U_w$ is a Jordan automorphism of $E$~\cite[\S2.8.6]{hancheolsen1984jordan}. Hence $U_w$ maps orthogonal projections to orthogonal projections. Suppose that $p_1$ were not minimal in $E$. Then $p_1=e_1+e_2$ with $e_1,e_2$ mutually orthogonal nonzero projections, and $p_2=U_wp_1=U_we_1+U_we_2$ is likewise a sum of two mutually orthogonal nonzero projections. Since $p_1\circ e_i=(e_1+e_2)\circ e_i=e_i$ and similarly $p_2\circ U_we_j=U_we_j$, the projections $e_i$ and $U_we_j$ lie in $E_1(p_1)$ and $E_1(p_2)$, respectively. Because $p_1\circ p_2=0$, Proposition~\ref{prop:peirce_decomp}(4) gives $e_i\circ U_we_j=0$. Consequently, $\{e_1,e_2,U_we_1,U_we_2\}$ would consist of four mutually orthogonal nonzero projections in $E$. This contradicts that $E$ has rank at most $3$. Hence $p_1$ and $p_2$ are minimal projections in $E$. By the same rank bound, $r$ is either $0$ or a minimal projection in $E$, because otherwise $p_1,p_2$ together with a nontrivial decomposition of $r$ would give at least four mutually orthogonal nonzero projections. Thus $\{p_1,p_2\}$ (if $r=0$) or $\{p_1,p_2,r\}$ (if $r\neq 0$) is a Jordan frame of minimal orthogonal projections summing to $1$ in $E$. It yields a simultaneous Peirce decomposition of $E$ (Proposition~\ref{prop:finite_dim_jordan}). Because the Peirce $1$-space of a minimal projection is one-dimensional~\cite[Lemma~2.9.4(ii)]{hancheolsen1984jordan}, we have
\[
E_1(p_1) = \mathbb{R}p_1, \qquad E_1(p_2) = \mathbb{R}p_2, \qquad E_1(r) = \mathbb{R}r \quad (\text{or } \{0\} \text{ if } r=0).
\]

By Proposition~\ref{prop:peirce_decomp}(5), an element operator commutes with a projection $p$ if and only if it belongs to $E_1(p)\oplus E_0(p)$ (that is, its $E_{1/2}(p)$ component vanishes). Every $b\in Q$ operator commutes with $p_1,p_2,r\in P$. Hence all off-diagonal Peirce components of $b$ relative to this Jordan frame vanish (writing $p_3:=r$ when $r\neq 0$, each $E_{ij}=E_{1/2}(p_i)\cap E_{1/2}(p_j)$ component). Therefore $b\in E_1(p_1)\oplus E_1(p_2)\oplus E_1(r)=\mathbb{R}p_1\oplus\mathbb{R}p_2\oplus\mathbb{R}r$. This algebra is associative, so $Q$ is associative.
\end{proof}

\begin{proposition}\label{prop:exceptional_part_nonviolation}
Let $M$ be a purely exceptional JBW algebra, and suppose $a_1,a_2,\allowbreak b_1,b_2\in M$ are contractions satisfying local operator commutativity~\eqref{eq:local_commutativity}. Then
\[
C_a\circ C_b = 0, \qquad K_J = 0, \qquad B^2 = S, \qquad \|B\|\leq 2,
\]
where $C_a, C_b$ are defined as in~\eqref{eq:C_def}. Moreover, if all four elements are symmetries, then $B^2 = 4\cdot 1$.
\end{proposition}

\begin{proof}
By Theorem~\ref{thm:structure_theorem}, $M$ is unitally Jordan isomorphic to $\mathcal{C}(X,H_3(\mathbb{O}))$. Any unital Jordan isomorphism between JB algebras is isometric~\cite[Proposition~3.4.3]{hancheolsen1984jordan}, so under this identification the norm on $\mathcal{C}(X,H_3(\mathbb{O}))$ is given by $\|f\| = \sup_{x\in X}\|f(x)\|_{H_3(\mathbb{O})}$. For each $x\in X$, the point evaluation $\mathrm{ev}_x\colon \mathcal{C}(X,H_3(\mathbb{O}))\to H_3(\mathbb{O})$ is a unital Jordan homomorphism. Evaluating~\eqref{eq:local_commutativity} at $x$ on the constant function $\hat{c}$ for any $c\in H_3(\mathbb{O})$ yields, by pointwise multiplication, $[T^{H_3(\mathbb{O})}_{a_i(x)}, T^{H_3(\mathbb{O})}_{b_j(x)}]c = 0$, where $T^{H_3(\mathbb{O})}$ denotes the Jordan multiplication operator on $H_3(\mathbb{O})$. Since $c$ is arbitrary, $(a_1(x),a_2(x),b_1(x),b_2(x))$ is a locally operator-commuting quadruple of contractions (or symmetries, if $a_i,b_j$ are symmetries) in $H_3(\mathbb{O})$ for every $x\in X$. Since $H_3(\mathbb{O})$ is finite-dimensional, it is a unital JBW algebra; by Corollary~\ref{cor:subalgebra_commutativity} and Lemma~\ref{lem:rank3_associative}, at each $x\in X$ at least one of the subalgebras generated by $\{a_1(x),a_2(x),1\}$ or $\{b_1(x),b_2(x),1\}$ is associative. By Theorem~\ref{thm:two_gen_commutativity}(2) and Proposition~\ref{prop:measure_properties}(3) (since $\mathrm{ev}_x$ is a Jordan homomorphism), at least one of $C_a(x)=C(a_1(x),a_2(x))$ or $C_b(x)=C(b_1(x),b_2(x))$ vanishes, so $(C_a\circ C_b)(x) = 0$. Proposition~\ref{prop:associative_jordan_poly} gives $K_J(x)=0$ and $B(x)^2 = S(x)$, while Proposition~\ref{prop:associative_side_bound} gives $\|B(x)\|_{H_3(\mathbb{O})}\leq 2$ (and $B(x)^2 = 4\cdot 1$ for symmetries). Since these relations hold pointwise for all $x\in X$ and $\|B\| = \sup_{x\in X}\|B(x)\|_{H_3(\mathbb{O})} \leq 2$, the assertions hold in $M$.
\end{proof}

The mechanism behind Proposition~\ref{prop:exceptional_part_nonviolation} is the rank bound $\operatorname{rank}(H_3(\mathbb{O}))=3$ combined with cross-party operator commutativity inside a single algebra, rather than exceptionality itself. Indeed, Lemma~\ref{lem:rank3_associative} applies to every finite-dimensional formally real Jordan algebra of rank at most~$3$, including the special algebras $M_2(\mathbb{C})_{\mathrm{sa}}$ and $M_3(\mathbb{C})_{\mathrm{sa}}$. In each such algebra, no pair of mutually operator-commuting unital subalgebras can both be non-associative, so every locally operator-commuting quadruple of contractions satisfies $\|B\|\leq 2$. By contrast, a two-qubit composite system $M_2(\mathbb{C})_{\mathrm{sa}}\otimes M_2(\mathbb{C})_{\mathrm{sa}}\cong M_4(\mathbb{C})_{\mathrm{sa}}$ has rank~$4$, which is the minimal rank needed to accommodate two mutually operator-commuting non-associative subalgebras. Proposition~\ref{prop:exceptional_part_nonviolation} therefore rules out Bell--CHSH violations within $M_{\mathrm{ex}}$ under internal operator commutativity, without prejudging whether violations could arise under an external composite-system construction for exceptional Jordan algebras.

\section{Upper Bounds on the Bell--CHSH Correlation}\label{main-theorem-section}

The algebraic measures of noncommutativity $C_a, C_b$ in~\eqref{eq:C_def} formulated by Jordan~\cite{jordan1933multiplikation} govern the upper bounds and exact suprema of Bell--CHSH correlations derived below.

\subsection{The Case of Contractions}

We first consider general locally operator-commuting contractions. Using the positive defect $D$ and the cross term $K_J$ from Section~\ref{CHSH-square-section}, we establish state-dependent and uniform upper bounds on $R_\varphi$ in terms of $C_a$ and $C_b$, and characterize the existence of a violating normal state via the spectrum of $D+K_J$.

\begin{proposition}\label{prop:global_deficit}
Let $M$ be a unital JBW algebra, and let $a_1,a_2,b_1,b_2\in M$ be a quadruple of contractions satisfying local operator commutativity~\eqref{eq:local_commutativity}. Let $C_a, C_b$, $S$, and $K_J$ be as in~\eqref{eq:C_def}, \eqref{eq:S_def}, and~\eqref{eq:KJ_def}, respectively. Recall $D = 4\cdot 1 - S$ from~\eqref{eq:D_def} and~\eqref{eq:defect_decomposition}, and define $G := |K_J| = (K_J^2)^{1/2}$ via continuous functional calculus in $M$. Then, for the CHSH operator $B$ in~\eqref{eq:B_def},
\begin{equation}\label{eq:global_deficit}
D\geq 0, \qquad B^2 = 4\cdot 1 - D - K_J, \qquad K_J^2 = C_a\circ C_b, \qquad G = (C_a\circ C_b)^{1/2}.
\end{equation}
Consequently, for every state $\varphi$ on $M$, the Bell--CHSH correlation value $R_\varphi$ in~\eqref{eq:R_varphi_def} satisfies
\begin{equation}\label{eq:deficit_upper_bound}
R_\varphi^2 \leq 1 + \frac{1}{4}\{\varphi(G) - \varphi(D)\} \leq 1 + \frac{1}{4}\varphi(G).
\end{equation}
In particular, if $R_\varphi > 1$, then necessarily $\varphi(G) > \varphi(D)$.
\end{proposition}

\begin{proof}
Lemma~\ref{lem:B2_TK} gives $B^2=S-K_J$ and Proposition~\ref{prop:defect_decomposition} gives $D=4\cdot 1-S\geq 0$ directly in $M$. To evaluate $K_J^2$, use the decomposition $M=M_{\mathrm{sp}}\oplus M_{\mathrm{ex}}$ of Theorem~\ref{thm:structure_theorem}. The local operator commutativity condition and the norm bounds on the four contractions pass to each nonzero summand. The Jordan polynomials $K_J,C_a,C_b$ also act componentwise. On the JW summand, $K_J^2=C_a\circ C_b$ by Lemma~\ref{lem:B2_TK}. On the purely exceptional summand, $K_J$ and $C_a\circ C_b$ both vanish by Proposition~\ref{prop:exceptional_part_nonviolation}. This proves $K_J^2=C_a\circ C_b$ on $M$, and taking the positive square root gives $G=(C_a\circ C_b)^{1/2}$. By Theorem~\ref{thm:associative_jb}, the unital JB subalgebra generated by $K_J$ and $1$ is isometrically isomorphic to $\mathcal{C}(\operatorname{sp}(K_J),\mathbb{R})$, with $K_J$ corresponding to the identity function $t\mapsto t$ on $\operatorname{sp}(K_J)\subset\mathbb{R}$. Under this isomorphism, $K_J^2$ corresponds to $t\mapsto t^2$, and $G=(K_J^2)^{1/2}$ corresponds to $t\mapsto \sqrt{t^2}=|t|$. Since $|t|+t\geq 0$ for all $t\in\operatorname{sp}(K_J)$, the continuous function $f(t)=(|t|+t)^{1/2}$ satisfies $f(t)^2=|t|+t$ on $\operatorname{sp}(K_J)$. Hence $G+K_J=f(K_J)^2\geq 0$ in $M$, which gives $-K_J\leq G$. Proposition~\ref{prop:state_norm}(1) then gives
\[
4R_\varphi^2 = \varphi(B)^2 \leq \varphi(B^2) = 4 - \varphi(D) - \varphi(K_J) \leq 4 - \varphi(D) + \varphi(G).
\]
Dividing by $4$ gives~\eqref{eq:deficit_upper_bound}, from which the necessary condition $\varphi(G)>\varphi(D)$ for $R_\varphi>1$ follows immediately.
\end{proof}

Although Sections~\ref{noncommutativity-measures-section} and~\ref{CHSH-square-section} work in arbitrary unital JB algebras, the results in this section are stated for unital JBW algebras because Proposition~\ref{prop:global_deficit} uses the direct-sum decomposition $M=M_{\mathrm{sp}}\oplus M_{\mathrm{ex}}$ to establish $K_J^2=C_a\circ C_b$, and because Definition~\ref{def:beta} takes the supremum over normal states. For an arbitrary unital JB algebra $J$, the canonical isometric embedding of $J$ as a weak$^*$-dense Jordan subalgebra of its bidual JBW algebra $J^{**}$~\cite[Theorems~4.4.3 and~4.4.10]{hancheolsen1984jordan} (see also~\cite[Theorem~1.4]{shultz1979normed}) preserves operator commutativity by separate weak$^*$-continuity of the Jordan product~\cite[Corollary~4.1.6]{hancheolsen1984jordan}. Since every state on $J$ extends to a normal state on $J^{**}$~\cite[Theorem~4.4.16]{hancheolsen1984jordan}, the upper bounds in Proposition~\ref{prop:global_deficit} and Theorem~\ref{thm:upper_bound} carry over directly to arbitrary unital JB algebras.

\begin{theorem}\label{thm:upper_bound}
Let $M$ be a unital JBW algebra, let $\varphi$ be an arbitrary state on $M$, and let $a_1,a_2,b_1,b_2\in M$ be contractions satisfying local operator commutativity~\eqref{eq:local_commutativity}. Since $C_a$ and $C_b$ are mutually operator-commuting positive elements by Corollary~\ref{cor:subalgebra_commutativity} and Proposition~\ref{prop:measure_properties}(2), $G = (C_a\circ C_b)^{1/2}$ is a well-defined positive element, and
\begin{equation}\label{eq:upper_bound}
R_\varphi^2 \leq 1 + \frac{1}{4}\varphi(G) \leq 1 + \frac{1}{4}\|C_a\circ C_b\|^{1/2} \leq 1 + \frac{1}{4}\sqrt{\|C_a\|\,\|C_b\|} \leq 2.
\end{equation}
Moreover, the state-dependent estimate
\begin{equation}\label{eq:state_dependent_bound}
R_\varphi^2 \leq 1 + \frac{1}{4}\sqrt{\varphi(C_a)\varphi(C_b)}
\end{equation}
holds for every state $\varphi$ on $M$.
\end{theorem}

\begin{proof}
By~\eqref{eq:deficit_upper_bound} in Proposition~\ref{prop:global_deficit}, we have $R_\varphi^2 \leq 1 + \frac{1}{4}\{\varphi(G)-\varphi(D)\} \leq 1 + \frac{1}{4}\varphi(G)$ for every state $\varphi$.

By Corollary~\ref{cor:subalgebra_commutativity} and Theorem~\ref{thm:two_gen_commutativity}(2), $C_a$ and $C_b$ operator commute and generate an associative JB subalgebra. Since $G\geq 0$ satisfies $0\leq G\leq \|G\|\cdot 1$, positivity and normalization give $\varphi(G)\leq\|G\|$. Together with $G^2 = C_a\circ C_b$ and the JB norm axiom $\|G\|^2 = \|G^2\|$, this yields $\varphi(G)\leq \|C_a\circ C_b\|^{1/2}$. Applying the norm inequality $\|x\circ y\|\leq\|x\|\|y\|$ gives $\|C_a\circ C_b\|^{1/2} \leq \sqrt{\|C_a\|\,\|C_b\|}$, and Proposition~\ref{prop:measure_properties}(4) provides $\|C_a\|\leq 4$ and $\|C_b\|\leq 4$, yielding the chain of inequalities~\eqref{eq:upper_bound}.

Let $Z$ be the unital associative JB subalgebra generated by $C_a$ and $C_b$. By Theorem~\ref{thm:associative_jb}, we may identify $Z$ with $\mathcal{C}(X,\mathbb{R})$ for a compact Hausdorff space $X$. In $Z$, set $g_a:=C_a^{1/2}$ and $g_b:=C_b^{1/2}$. The positive square root of the pointwise product $C_a\circ C_b$ is the pointwise product of their positive square roots, so $G=g_a\circ g_b$. Applying the Cauchy--Schwarz inequality (Proposition~\ref{prop:state_norm}(2)) to $\varphi$ on $Z$, we obtain
\begin{equation}\label{eq:cauchy_schwarz_G}
\varphi(G)^2 = \varphi(g_a\circ g_b)^2 \leq \varphi(g_a^2)\varphi(g_b^2) = \varphi(C_a)\varphi(C_b).
\end{equation}
Combining this with the first inequality of~\eqref{eq:upper_bound} proves~\eqref{eq:state_dependent_bound}.
\end{proof}

The rightmost inequality $R_\varphi^2\leq 2$ in~\eqref{eq:upper_bound} yields $R_\varphi\leq\sqrt{2}$, or equivalently $|\varphi(B)|\leq 2\sqrt{2}$, for every state $\varphi$ on a unital JBW algebra $M$ and every locally operator-commuting quadruple of contractions. This establishes Tsirelson's bound~\cite{cirel1980quantum} in the framework of JBW algebras under local operator commutativity. The numerical bound also follows from Hamhalter and Turilova~\cite[Theorem~2.3, p.~218]{hamhalter2024violation}. On the underlying real vector space, $Q(x,y)=\varphi(x\circ y)$ is a positive semidefinite symmetric bilinear form, and each contraction $x$ satisfies $Q(x,x)=\varphi(x^2)\leq 1$. Applying their theorem with this $Q$ gives $R_\varphi\leq\sqrt{2}$. 

\begin{corollary}\label{cor:commuting_nonviolation}
Under the assumptions of Theorem~\ref{thm:upper_bound}, if a state $\varphi$ on $M$ satisfies $\varphi(C_a)=0$ or $\varphi(C_b)=0$, then $R_\varphi\leq 1$. In particular, if the two observables on either side operator commute, then $R_\varphi\leq 1$ for every state $\varphi$ on $M$.
\end{corollary}

\begin{proof}
If $\varphi(C_a)=0$ or $\varphi(C_b)=0$, then~\eqref{eq:state_dependent_bound} of Theorem~\ref{thm:upper_bound} immediately gives $R_\varphi^2 \leq 1 + \frac{1}{4}\sqrt{\varphi(C_a)\varphi(C_b)} = 1$, and hence $R_\varphi\leq 1$ (since $R_\varphi\geq 0$). If the two observables on one side operator commute, then Proposition~\ref{prop:measure_properties}(3) shows that $C_a=0$ (or $C_b=0$), so $\varphi(C_a)=0$ (or $\varphi(C_b)=0$) for every state $\varphi$, giving the same conclusion.
\end{proof}

As Example~\ref{ex:nonlocal_counterexample} below demonstrates, the assumption of local operator commutativity~\eqref{eq:local_commutativity} in Theorem~\ref{thm:upper_bound} cannot be omitted in general.

\begin{example}\label{ex:nonlocal_counterexample}
In $M = M_2(\mathbb{C})_{\mathrm{sa}}$, set
\[
a_1 = 1, \qquad a_2 = \sigma_z, \qquad b_1 = \frac{\sigma_x+\sigma_z}{\sqrt{2}}, \qquad b_2 = \frac{\sigma_x-\sigma_z}{\sqrt{2}},
\]
where $\sigma_x$ and $\sigma_z$ are the Pauli matrices. Since $\sigma_z$ does not operator commute with $b_1$ or $b_2$,~\eqref{eq:local_commutativity} fails. Because $a_1=1$ operator commutes with all elements, $C_a = C(1,\sigma_z) = 0$ and $(C_a\circ C_b)^{1/2}=0$. Thus the right-hand side of the estimate $R_\varphi^2\leq 1+\frac{1}{4}\|C_a\circ C_b\|^{1/2}$ in~\eqref{eq:upper_bound} would be $1$, as would the state-dependent upper bound in~\eqref{eq:state_dependent_bound}. Direct substitution in~\eqref{eq:KJ_def} gives $K_J=-2\sigma_x$, so $|K_J|=2\cdot 1$ in this example. However,
\[
B = a_1\circ(b_1+b_2) + a_2\circ(b_1-b_2) = 1\circ\sqrt{2}\sigma_x + \sigma_z\circ\sqrt{2}\sigma_z = \sqrt{2}\,\sigma_x + \sqrt{2}\cdot 1,
\]
and in the eigenstate $\varphi$ of $\sigma_x$ with eigenvalue $1$ we have $\varphi(B) = 2\sqrt{2}$, giving $R_\varphi^2 = 2$. Then
\[
R_{\varphi}^2 = 2 > 1 = 1 + \frac{1}{4}\|C_a \circ C_b\|^{1/2}.
\]
Thus~\eqref{eq:upper_bound} does not hold in general without local operator commutativity~\eqref{eq:local_commutativity}.
\end{example}

\begin{definition}\label{def:beta}
Let $M$ be a unital JBW algebra and let $a_1,a_2,b_1,b_2\in M$ be a locally operator-commuting quadruple of contractions. Define
\begin{equation}\label{eq:beta_def}
\beta := \sup_{\varphi\text{ normal}} R_\varphi = \sup_{\varphi\text{ normal}} \frac{1}{2}|\varphi(B)| = \frac{\|B\|}{2},
\end{equation}
where $B$ and $R_\varphi$ are defined in~\eqref{eq:B_def} and~\eqref{eq:R_varphi_def}, and the supremum is taken over all normal states $\varphi$ on $M$ (Proposition~\ref{prop:state_norm}(3)). Here the quadruple of observables is fixed and the supremum is taken solely over states; we do not assume that the supremum is attained by a normal state.
\end{definition}

\begin{corollary}\label{cor:contraction_criterion}
Fix a locally operator-commuting quadruple of contractions $a_1,a_2,\allowbreak b_1,b_2$ in a unital JBW algebra $M$, and let $D, K_J$ be as in Proposition~\ref{prop:global_deficit}. Then
\begin{equation}\label{eq:contraction_criterion}
\beta^2 = 1 - \frac{1}{4}\min\operatorname{sp}(D+K_J),
\end{equation}
where $\operatorname{sp}(D+K_J)$ denotes the spectrum of $D+K_J$ in the associative JB subalgebra generated by $D+K_J$ and $1$ (which is independent of the ambient unital JB subalgebra containing $D+K_J$ and $1$). Consequently, there exists a normal state $\varphi$ on $M$ satisfying $R_\varphi > 1$ for this fixed CHSH operator $B$ if and only if $D+K_J \not\geq 0$.
\end{corollary}

\begin{proof}
By Definition~\ref{def:beta} and the JB norm axiom $\|B\|^2 = \|B^2\|$, we have $4\beta^2 = \|B\|^2 = \|B^2\|$. By Proposition~\ref{prop:global_deficit}, $B^2 = 4\cdot 1 - (D+K_J) \geq 0$. Since the norm of a positive element equals the maximum of its spectrum and continuous functional calculus (spectral mapping) gives $\operatorname{sp}(4\cdot 1 - (D+K_J)) = \{4-\lambda : \lambda\in\operatorname{sp}(D+K_J)\}$, it follows that
\[
4\beta^2 = \|B\|^2 = \|B^2\| = \max\operatorname{sp}(B^2) = \max_{\lambda\in\operatorname{sp}(D+K_J)}(4-\lambda) = 4 - \min\operatorname{sp}(D+K_J).
\]
Since an element is positive if and only if its spectrum is nonnegative, $\beta > 1$ is equivalent to $D+K_J \not\geq 0$. By the normal-state characterization of the supremum (Proposition~\ref{prop:state_norm}(3)), $\beta > 1$ holds if and only if there exists a normal state $\varphi$ with $R_\varphi > 1$. In particular, this criterion is a spectral restatement of $\|B\|>2$ via the definition of $\beta$ and the identity $B^2=4\cdot 1-(D+K_J)$.
\end{proof}

\subsection{The Case of Symmetries}

We now specialize to symmetries ($a_i^2 = b_j^2 = 1$), for which the defect $D$ vanishes. This yields an exact formula for the supremum $\beta$ in terms of $\|C_a\circ C_b\|^{1/2}$, which further simplifies to $\beta^2 = 1 + \frac{1}{4}\sqrt{\|C_a\|\,\|C_b\|}$ when the generated local subalgebras satisfy the Schlieder property.

\begin{theorem}\label{thm:exact_bound}
Let $M$ be a unital JBW algebra, and let $a_1,a_2,b_1,b_2\in M$ be symmetries ($a_i^2 = b_j^2 = 1$) satisfying local operator commutativity~\eqref{eq:local_commutativity}. Then
\begin{equation}\label{eq:exact_bound}
\beta^2 = 1 + \frac{1}{4}\|C_a\circ C_b\|^{1/2}.
\end{equation}
Consequently, there exists a normal state $\varphi$ on $M$ with $R_\varphi > 1$~\eqref{eq:R_varphi_def} if and only if $C_a\circ C_b\neq 0$.
\end{theorem}

\begin{proof}
For symmetries we have $u\circ v=0$ and $u^2+v^2=4\cdot 1$, so $D=0$. Proposition~\ref{prop:global_deficit} gives $B^2=4\cdot 1-K_J$ and $K_J^2=C_a\circ C_b$. Set $p=(1+a_1)/2$. Then $p$ is a projection and $T_{a_1}=2T_p-I$, where $I$ denotes the identity operator on $M$. By Proposition~\ref{prop:peirce_decomp}(1),
\[
\left.T_{a_1}^2\right|_{M_\lambda(p)}
=\left.(2T_p-I)^2\right|_{M_\lambda(p)}
=(2\lambda-1)^2 I_{M_\lambda(p)}
=\begin{cases}
I_{M_\lambda(p)}, & \lambda\in\{0,1\},\\
0, & \lambda=\frac{1}{2}.
\end{cases}
\]
Here $I_{M_\lambda(p)}$ denotes the identity on $M_\lambda(p)$. Thus
\[
h:=T_{a_1}^2a_2 \in M_1(p)\oplus M_0(p).
\]
By Proposition~\ref{prop:peirce_decomp}(5), $h$ operator commutes with $p$, and hence with $a_1$ because $T_{a_1}=2T_p-I$. Since $h=a_1\circ(a_1\circ a_2)$ belongs to the Jordan subalgebra generated by $a_1$ and $a_2$, it also operator commutes with $b_1$ and $b_2$ by Corollary~\ref{cor:subalgebra_commutativity}. Writing $K_J(x_1,x_2,y_1,y_2) := 2\{(x_1\circ y_1)\circ(x_2\circ y_2) - (x_1\circ y_2)\circ(x_2\circ y_1)\}$ for the polynomial in~\eqref{eq:KJ_def}, Proposition~\ref{prop:associative_jordan_poly} therefore gives $K_J(a_1,h,b_1,b_2)=0$.

Since $a_1^2=1$, we have $U_{a_1}=2T_{a_1}^2-I$. Thus
\[ h=T_{a_1}^2a_2=\frac{a_2+U_{a_1}a_2}{2}. \]

By local operator commutativity, $T_{a_1}^2b_j=T_{a_1}T_{b_j}a_1=T_{b_j}T_{a_1} a_1=T_{b_j}1=b_j$, so $U_{a_1} b_j=b_j$ for $j=1,2$. Also, $T_{a_1}^2a_1=a_1$, so $U_{a_1} a_1=a_1$. The cross term~\eqref{eq:KJ_def} is linear in its second argument, so $K_J + K_J(a_1,U_{a_1} a_2,b_1,b_2) = 2K_J(a_1,h,b_1,b_2) = 0$, whence $K_J(a_1,U_{a_1} a_2,b_1,b_2) = -K_J$.

Since $U_{a_1}$ is a unital Jordan automorphism~\cite[\S2.8.6]{hancheolsen1984jordan} that fixes $a_1,b_1,b_2$, we have $U_{a_1} K_J = K_J(U_{a_1} a_1, U_{a_1} a_2, U_{a_1} b_1, U_{a_1} b_2) = K_J(a_1, U_{a_1} a_2, b_1, b_2) = -K_J$. It preserves the spectrum, which gives $\operatorname{sp}(K_J)=-\operatorname{sp}(K_J)$ and $-\min\operatorname{sp}(K_J)=\|K_J\|$. Corollary~\ref{cor:contraction_criterion} with $D=0$ therefore gives
\[
4\beta^2=4-\min\operatorname{sp}(K_J)=4+\|K_J\|=4+\|C_a\circ C_b\|^{1/2}.
\]
The last equality uses $K_J^2=C_a\circ C_b$ and the JB norm identity $\|K_J^2\|=\|K_J\|^2$. By Definition~\ref{def:beta}, a violating normal state exists precisely when $\beta>1$, which is equivalent to $C_a\circ C_b\neq 0$.
\end{proof}

When $M$ is a JW algebra, write $a_i=2P_i-1$ and $b_j=2Q_j-1$ with projections $P_i,Q_j$. Then $[a_1,a_2]=4[P_1,P_2]$ and $[b_1,b_2]=4[Q_1,Q_2]$, so Lemma~\ref{lem:B2_TK} gives $K_J=16[P_1,P_2][Q_1,Q_2]$ in $W^*(M)$. Since $\|C_a\circ C_b\|^{1/2}=\|K_J\|$, equation~\eqref{eq:exact_bound} becomes $\beta^2=1+4\|[P_1,P_2][Q_1,Q_2]\|$. Thus $2\beta$ equals Landau's supremum $\beta_{\mathrm{Landau}}=2\sqrt{1+4\|[P_1,P_2][Q_1,Q_2]\|}$ in a faithful representation~\cite[Corollary~2, p.~55]{landau1987violation}. The violation criterion of Theorem~\ref{thm:exact_bound} becomes Landau's condition $[P_1,P_2][Q_1,Q_2]\neq0$~\cite[Corollary~1, p.~55]{landau1987violation}. In a general JBW algebra, the purely exceptional summand contributes $C_a\circ C_b=0$ (Proposition~\ref{prop:exceptional_part_nonviolation}), so only the JW summand can produce a violation.

The Schlieder results below concern the norm-closed local subalgebras $N_a$ and $N_b$ of Definition~\ref{def:schlieder_property}, which lie in the weak$^*$-closed local subalgebras $A_a$ and $A_b$ of Corollary~\ref{cor:subalgebra_commutativity}. The Schlieder property of the weak$^*$-closed pair $(A_a,A_b)$ implies that of $(N_a,N_b)$, so the results below also hold under the former hypothesis.

\begin{corollary}\label{cor:schlieder_violation}
Under the hypotheses of Theorem~\ref{thm:exact_bound} (a locally operator-commuting quadruple of symmetries in a unital JBW algebra $M$), if in addition the pair of subalgebras $(N_a,N_b)$ satisfies the Schlieder property (Definition~\ref{def:schlieder_property}), then there exists a normal state $\varphi$ on $M$ violating the Bell--CHSH inequality ($R_\varphi > 1$) if and only if $C_a\neq 0$ and $C_b\neq 0$.
\end{corollary}

\begin{proof}
Since $C_a\in N_a$ and $C_b\in N_b$ are positive elements, the Schlieder property gives $C_a\circ C_b\neq 0 \iff C_a\neq 0$ and $C_b\neq 0$. The claim follows immediately from Theorem~\ref{thm:exact_bound}.
\end{proof}

\begin{lemma}\label{lem:schlieder_norm_multiplicativity}
Let $M$ be a unital JBW algebra, let $a_1,a_2,b_1,b_2\in M$ satisfy local operator commutativity~\eqref{eq:local_commutativity}, and let $N_a$ and $N_b$ be as in Definition~\ref{def:schlieder_property}. Then the pair $(N_a,N_b)$ satisfies the Schlieder property (Definition~\ref{def:schlieder_property}) if and only if
\begin{equation}\label{eq:schlieder_norm_product}
\|h\circ k\| = \|h\|\|k\| \qquad \text{for all } h\in N_a,\ k\in N_b.
\end{equation}
In particular, when this holds, $\|C_a\circ C_b\| = \|C_a\|\|C_b\|$.
\end{lemma}

\begin{proof}
$(\Leftarrow)$ Assume~\eqref{eq:schlieder_norm_product} holds. For any $h\in N_a\setminus\{0\}$ and $k\in N_b\setminus\{0\}$, we have $\|h\|>0$ and $\|k\|>0$, so~\eqref{eq:schlieder_norm_product} gives $\|h\circ k\| = \|h\|\|k\| > 0$, whence $h\circ k\neq 0$. Thus $(N_a,N_b)$ satisfies the Schlieder property.

$(\Rightarrow)$ Assume $(N_a,N_b)$ satisfies the Schlieder property. Since $\|h\circ k\|\leq \|h\|\|k\|$ holds automatically by the JB norm axiom, we need only prove the reverse inequality.

Fix arbitrary $h\in N_a$ and $k\in N_b$, and write $s=\|h\|$ and $t=\|k\|$. The result is immediate if either norm is zero. Otherwise, Corollary~\ref{cor:subalgebra_commutativity} and Theorems~\ref{thm:two_gen_commutativity}(2) and~\ref{thm:associative_jb} identify the unital JB subalgebra generated by $h,k$, and $1$ with some $\mathcal{C}(X,\mathbb{R})$. Writing $r_+ := \max(r,0)$, for $0<\epsilon<\min(s,t)$, set
\[
f=(|h|-(s-\epsilon)\cdot 1)_+,\qquad g=(|k|-(t-\epsilon)\cdot 1)_+.
\]
Continuous functional calculus puts $f$ in $N_a$ and $g$ in $N_b$. Both are nonzero since $|h|$ and $|k|$ attain their sup norms in $\mathcal{C}(X,\mathbb{R})$. The Schlieder property gives $f\circ g\neq 0$, so there is an $x\in X$ with $|h(x)|>s-\epsilon$ and $|k(x)|>t-\epsilon$. Hence $\|h\circ k\|\geq |h(x)k(x)|>(s-\epsilon)(t-\epsilon)$. Letting $\epsilon\downarrow0$ gives the reverse inequality for arbitrary $h,k$. Taking $h=C_a$ and $k=C_b$ gives the final assertion.
\end{proof}

Section~\ref{preliminary-section} recalls the equivalence of $C^*$-independence with norm multiplicativity (Florig and Summers) and of the Schlieder property with simultaneous state extendability (Hamhalter). The proof above instead reduces two operator-commuting elements to the associative algebra $\mathcal{C}(X,\mathbb{R})$ via Theorem~\ref{thm:two_gen_commutativity}(2), which gives~\eqref{eq:schlieder_norm_product} directly.

\begin{corollary}\label{cor:schlieder_exact_bound}
Under the hypotheses of Corollary~\ref{cor:schlieder_violation} (a locally operator-commuting quadruple of symmetries $a_1,a_2,b_1,b_2$ in a unital JBW algebra $M$ such that $(N_a,N_b)$ satisfies the Schlieder property), we have
\begin{equation}\label{eq:beta2_schlieder}
\beta^2 = 1 + \frac{1}{4}\sqrt{\|C_a\|\,\|C_b\|}.
\end{equation}
\end{corollary}

\begin{proof}
This follows immediately by substituting $\|C_a\circ C_b\| = \|C_a\|\|C_b\|$ from Lemma~\ref{lem:schlieder_norm_multiplicativity} into~\eqref{eq:exact_bound} of Theorem~\ref{thm:exact_bound}.
\end{proof}

Corollary~\ref{cor:schlieder_exact_bound} extends Landau's result for $C^*$-algebras~\cite[Proposition~4, p.~55]{landau1987violation} to the framework of JBW algebras. Landau~\cite[Definition and Proposition~4, p.~55]{landau1987violation} defined the Bell operator in terms of projections $P_i,Q_j$ ($P_i^2=P_i$, $Q_j^2=Q_j$). He assumed that the $C^*$-algebras generated by $P_1,P_2$ and by $Q_1,Q_2$ are independent, that is, they commute and satisfy the Schlieder property. Under this assumption he obtained the supremum $\beta_{\mathrm{Landau}} = 2\sqrt{1 + 4\|[P_1,P_2]\|\,\|[Q_1,Q_2]\|}$ (relative to the classical bound $2$). Our Schlieder hypothesis on the norm-closed subalgebras $N_a$ and $N_b$ is the Jordan counterpart of this independence condition. With $a_i=2P_i-1$ and $b_j=2Q_j-1$ as above, $\|C_a\|^{1/2}=\|[a_1,a_2]\|=4\|[P_1,P_2]\|$ and $\|C_b\|^{1/2}=4\|[Q_1,Q_2]\|$. Hence $\frac{1}{4}\sqrt{\|C_a\|\,\|C_b\|}=4\|[P_1,P_2]\|\,\|[Q_1,Q_2]\|$. Our correlation normalization is $R_\varphi=\frac{1}{2}|\varphi(B)|$ in~\eqref{eq:R_varphi_def}, with classical bound $1$. Therefore $\beta=\frac{1}{2}\beta_{\mathrm{Landau}}$, and~\eqref{eq:beta2_schlieder} agrees with Landau's formula, including the numerical coefficient.

As Example~\ref{ex:schlieder_counterexample} below shows,~\eqref{eq:beta2_schlieder} fails in general without the Schlieder property.

\begin{example}\label{ex:schlieder_counterexample}
In the direct-sum algebra $M = M_2(\mathbb{C})_{\mathrm{sa}}\oplus M_2(\mathbb{C})_{\mathrm{sa}}$, set
\[
a_1 = (\sigma_x, 1), \qquad a_2 = (\sigma_z, 1), \qquad b_1 = \left(1, \frac{\sigma_x+\sigma_z}{\sqrt{2}}\right), \qquad b_2 = \left(1, \frac{\sigma_x-\sigma_z}{\sqrt{2}}\right).
\]
Local operator commutativity is satisfied, but the Schlieder property fails because $a_1\circ a_2 = (0,1)\in N_a$ and $b_1\circ b_2 = (1,0)\in N_b$ have zero product. We obtain $C_a = (4\cdot 1, 0)$ and $C_b = (0, 4\cdot 1)$, so $C_a\circ C_b = 0$. By Theorem~\ref{thm:exact_bound}, $\beta = 1$; however, $\|C_a\| = \|C_b\| = 4$, giving $1 + \frac{1}{4}\sqrt{\|C_a\|\,\|C_b\|} = 2$. Then
\[
\beta^2 = 1 \neq 2 = 1 + \frac{1}{4}\sqrt{\|C_a\|\,\|C_b\|}.
\]
Hence~\eqref{eq:beta2_schlieder} does not hold in general without the Schlieder property.
\end{example}

\section{Concluding Remarks}\label{concluding-remarks-section}

We have used the negative of the Jordan commutator square~\cite{jordan1933multiplikation} as a positive measure $C(a,b)$ of noncommutativity of two elements in a unital JB algebra.
Our main conclusions are fourfold. First, $C(a,b)$ is nonnegative in any unital JB algebra, vanishes if and only if $a$ and $b$ operator commute, and attains the sharp bound $4\cdot 1$ on contractions (Section~\ref{noncommutativity-measures-section}). Second, for locally operator-commuting contractions in a unital JB algebra, the unsharpness defect $D = 4\cdot 1 - S$ admits an explicit positive decomposition in terms of the local unsharpness operators $1-a_i^2$ and $1-b_j^2$ (Section~\ref{CHSH-square-section}). Third, for locally operator-commuting contractions in the purely exceptional summand $M_{\mathrm{ex}}$, the Bell--CHSH inequality is not violated, as a consequence of the rank-$3$ constraint on $H_3(\mathbb{O})$ under internal operator commutativity (Section~\ref{exceptional-jordan-algebras-section}). Fourth, across arbitrary JBW algebras, Bell--CHSH correlations for contractions obey upper bounds governed by $C_a$ and $C_b$ (Section~\ref{main-theorem-section}). For a fixed locally operator-commuting quadruple of contractions in a unital JBW algebra, a violating normal state exists exactly when $D+K_J$ has negative spectrum (Corollary~\ref{cor:contraction_criterion}). For symmetries, the exact supremum over normal states is $\beta = \sqrt{1+\frac{1}{4}\|C_a\circ C_b\|^{1/2}}$, which simplifies to $\beta = \sqrt{1+\frac{1}{4}\sqrt{\|C_a\|\,\|C_b\|}}$ under the Schlieder property. 

\backmatter

\section*{Statements and Declarations}

\subsection*{Funding}
This work was supported by JSPS KAKENHI Grant Number 25K03811.

\subsection*{Competing Interests}
The author has no relevant financial or non-financial interests to disclose.

\subsection*{Data Availability}
Data sharing is not applicable to this article as no datasets were generated or analyzed during the current study.

\subsection*{AI Use Declaration}
I used OpenAI's ChatGPT for English-language editing and to suggest revisions to proofs. I developed the research ideas, verified the revised arguments, and take responsibility for the final manuscript.

\bibliography{kitajima}

\end{document}